\documentclass[11pt,a4paper]{article}

\usepackage[T1]{fontenc}
\usepackage{lmodern}
\usepackage[margin=25mm]{geometry}
\usepackage[version=4]{mhchem}
\usepackage{siunitx}
\usepackage{amsmath}
\usepackage{graphicx}
\graphicspath{{figures/}}
\usepackage{booktabs}
\usepackage{tabularx}
\usepackage[super,comma,sort&compress]{natbib}
\usepackage{multibib}
\newcites{methods}{References}
\usepackage{authblk}
\usepackage{setspace}
\usepackage{caption}
\usepackage{url}

\DeclareCaptionLabelSeparator{bar}{ | }
\renewcommand{\figurename}{Fig.}
\newcommand{\extendeddata}{%
  \setcounter{figure}{0}%
  \renewcommand{\figurename}{Extended Data Fig.}}
\newcommand*\tstar{\ensuremath{t^{*}}}
\newcommand*\Lw{\ensuremath{\langle L\rangle_{\mathrm w}}}
\newcommand*\LPS{a-\ce{Li3PS4}}
\newcommand*\LLZO{a-\ce{Li7La3Zr2O12}}
\newcommand*\LPSCl{a-\ce{Li6PS5Cl}}

\title{\textbf{Vacancy relays suppress backward hopping in ion-conducting glasses}}
\author[1]{Zhimin Chen}
\author[1]{James A. Dawson}
\affil[1]{The University of Manchester, Manchester, United Kingdom}
\date{}

\begin{document}
\maketitle
\onehalfspacing

\noindent Ions in disordered solids often hop back to the sites they have just vacated, which limits their net displacement. Whether these returns are governed by the response of neighbouring ions or by a static landscape of energy barriers is an open question. Here we show, by repeatedly simulating three glassy lithium electrolytes from identical atomic coordinates, that an ion is about half as likely to return when a neighbour refills its site. For the same ion leaving the same site, refilling lowers its return probability by about 24 percentage points, so static disorder alone cannot explain backward motion. When refilling is prevented, the return probability is comparable to that for vacant sites. The refilling ion is almost always a nearest neighbour, and vacancies are relayed along strings of ions. Fewer than 5\% of ions belong to strings, yet they contribute about two-fifths of the squared collective displacement. Displacements add in strings that form open chains and cancel in closed loops. In glassy \ce{Li6PS5Cl}, the fraction of string members in closed loops grows from below 1\% to about 30\% on cooling, and we therefore predict that the Haven ratio will rise, from about 0.8 to about 1.2.

\bigskip

Ions in disordered solids move by hopping between neighbouring sites, and many hops are soon followed by a hop back to the original site.\cite{heuer2002} This backward motion limits the net displacement of the ions and has been related to the frequency dependence of the conductivity of disordered ionic conductors.\cite{funke1990,funke1993,sidebottom2009} In the jump relaxation model\cite{funke1990,funke1993} and the related concept of mismatch and relaxation,\cite{funke2002} a hop creates a mismatch between the ion and its neighbours, which relaxes either through the return of the ion or through a rearrangement of the neighbouring ions that accommodates it at its new position.\cite{kunow2003} Backward motion is then a many-body effect. However, the conductivity dispersion is also reproduced by non-interacting ions hopping over a static distribution of energy barriers, in which an ion tends to return across the low barrier it has just crossed.\cite{dyre2000} The origin of backward motion is therefore difficult to deduce from conductivity alone.

The simplest rearrangement of the neighbours is the occupation of the vacated site by another ion. In a crystal, an atom that has exchanged positions with a vacancy is more likely to jump back than to any one of the other neighbouring sites.\cite{compaan1956,murch1989} The situation changes if a second atom jumps into the vacancy and leaves a vacancy farther away from the first atom. Ion transport in alkali silicate glasses, in which the sites only slightly outnumber the ions,\cite{lammert2003} has likewise been described in terms of mobile vacancies.\cite{cormack2002,lammert2010} It is difficult to isolate the role of the neighbouring ion in a glass, since the local environment of a site may favour the return of the original ion and at the same time hinder the migration of a neighbour into this site. We therefore run simulations from the same atomic configuration with different initial velocities.\cite{widmercooper2004} In some runs the initial site of a given ion is refilled, and in others it remains vacant (Fig.~\ref{fig:return}a). If the ions hopped independently over static energy barriers, the same ion would return with the same probability in both sets of runs.

A hop that is not reversed does not necessarily contribute to charge transport, because the displacements of different ions can add or cancel in the collective displacement on which the conductivity depends.\cite{murch1982,marcolongo2017,francelanord2019,vargasbarbosa2020} Mobile particles that occupy positions vacated by others form strings, which have been observed in supercooled liquids\cite{donati1998,starr2013} and in superionic crystals.\cite{xu2012,annamareddy2017} When a string closes on itself, every member changes its site and almost no charge is displaced, as in the closed loops observed in tetragonal \ce{Li7La3Zr2O12}.\cite{burbano2016} A chain of replacements that does not close on itself transfers a vacancy from one of its ends to the other.

Here we show that the refilling of a vacated site suppresses the return of the departing ion in glassy \ce{Li3PS4}, \ce{Li7La3Zr2O12}, and \ce{Li6PS5Cl}, candidate electrolytes for all-solid-state batteries.\cite{janek2016,famprikis2019,hayashi2001,tatsumisago2013,stoffler2019,kalita2012} The same ion leaving the same site is less likely to return when a neighbour has refilled the site, so that differences in local structure between sites cannot fully account for backward motion. The refilling ion is almost always a nearest neighbour, and the vacancy is thereby relayed along a string of ions, whose topology determines how much charge is displaced. In glassy \ce{Li6PS5Cl}, closed loops become more frequent on cooling, and we predict that its Haven ratio (the ratio of the tracer to the charge diffusion coefficient) will increase.

\section*{Results}
\subsection*{Refilled sites suppress return}
We compare the backward motion of the same Li ion when its initial site is refilled by a neighbouring ion and when the site remains vacant. In molecular dynamics (MD) simulations started from identical atomic positions, we follow each ion over two consecutive intervals of duration \tstar{}, the time at which the distribution of Li displacements deviates most from a Gaussian (Methods). At \tstar{}, the correlation between successive displacements of the Li ions is still negative, even for the most mobile ions (Extended Data Fig.~\ref{edfig:regime}a), and the framework has yet to relax on the nearest-neighbour length scale (Extended Data Fig.~\ref{edfig:regime}b). We can thus follow the occupation of a site while the Li ion tends to move back.

\begin{figure}
  \centering
  \includegraphics[width=\textwidth]{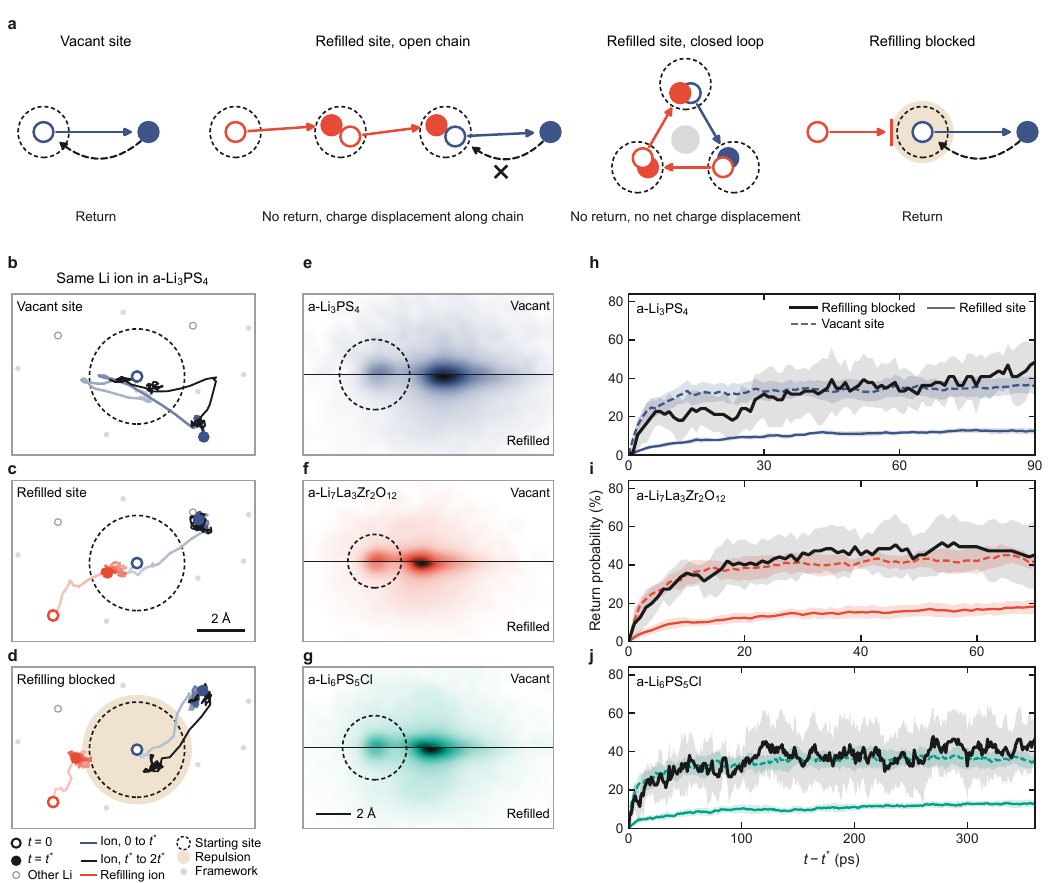}
  \caption{\textbf{Return of an ion to a vacant and to a refilled site.} \textbf{a}, Schematic of an ion (blue) leaving its site (dashed circle). The ion tends to return if the site is left vacant. A neighbour (red) that refills the site suppresses return, and these replacements form an open chain or a closed loop around an anion (grey). If a short-range repulsion (shaded) prevents other Li ions from entering the site, the ion tends to return. \textbf{b}--\textbf{d}, Trajectories of the same Li ion in \LPS{} with identical initial coordinates and different initial velocities. In \textbf{b}, the original ion returns. In \textbf{c}, a second ion (red) occupies the site. In \textbf{d}, a short-range repulsion (shaded) prevents the second ion from entering the site, and the original ion returns. \textbf{e}--\textbf{g}, Projected positions of the 5\% most mobile Li ions at $2\tstar$ relative to their starting site (circle), with the first hop pointing right. Upper halves show sites vacant at \tstar{} and lower halves refilled sites. Colour gives probability on a square-root scale. \textbf{h}--\textbf{j}, For ions that have left selected sites by \tstar{}, the percentage within $\delta$ of their starting site as a function of time after \tstar{}. Black lines show runs with refilling blocked. Coloured lines show the same sites in runs without repulsion, either vacant (dashed) or refilled (solid) at \tstar{}. Shading indicates 95\% confidence intervals. Panels \textbf{b}--\textbf{j} show \LPS{} and \LLZO{} at 600~K and \LPSCl{} at 300~K.}
  \label{fig:return}
\end{figure}

In two such simulations, the same Li ion in \LPS{} returns when its site is vacant at \tstar{} (Fig.~\ref{fig:return}b) and remains at its new position when a neighbouring ion has entered the site (Fig.~\ref{fig:return}c). Of the Li ions that leave their sites, 27--31\% are found within a distance $\delta$ of their initial positions at $2\tstar$ if their sites are vacant at \tstar{}, compared with 11--16\% if the sites are refilled (Supplementary Table~3). Here $\delta = 0.6\,r_{\mathrm{nn}}$, where $r_{\mathrm{nn}}$ is the median nearest-neighbour Li--Li distance. The probability density of the positions of the most mobile ions at $2\tstar$ has maxima at the initial position and at the position reached after the first hop (Fig.~\ref{fig:return}e--g), and the former is considerably less pronounced when another Li ion has occupied the site. For these ions, the return probability for vacant sites is two to three times that for refilled sites, and this ratio varies little with temperature (Supplementary Fig.~6).

These probabilities include ions from sites with different local environments. To eliminate these differences, we compare the same Li ion across runs initiated from the same atomic configuration, an isoconfigurational ensemble.\cite{widmercooper2004} An ion whose site is refilled in some runs and vacant in others is less likely to return when its site is refilled, by about 24 percentage points on average in each of the three electrolytes (Supplementary Table~3). The same ion also retraces slightly less of its displacement (Supplementary Fig.~5 and Supplementary Note~5). The differences in the local structure from site to site thus cannot fully account for the differences in backward motion.

The reduction in backward motion when a site is refilled may occur because a second Li ion occupying the initial site hinders the backward jump of the first ion. It may also arise from a single cooperative rearrangement that both displaces the first ion farther from its initial site and brings a second ion into that site. These two mechanisms can coexist. To test whether refilling itself reduces return, we repeat some runs with a short-range repulsion that excludes other Li ions from selected sites and does not act on their original occupants (Fig.~\ref{fig:return}a,d). Of the ions away from these sites at \tstar{}, 45--48\% have returned at $2\tstar$. Without repulsion, 35--42\% return if the same sites are vacant and 12--18\% if refilled (Fig.~\ref{fig:return}h--j). The return probability with refilling blocked is thus comparable to that for vacant sites and far above that for refilled sites. Among all ions that start at these sites, markedly fewer are away from them at $2\tstar$ when refilling is blocked (Supplementary Note~5). Refilling is therefore one cause of reduced return.

\subsection*{Nearest neighbours relay the vacancy}
\begin{figure}
  \centering
  \includegraphics[width=\textwidth]{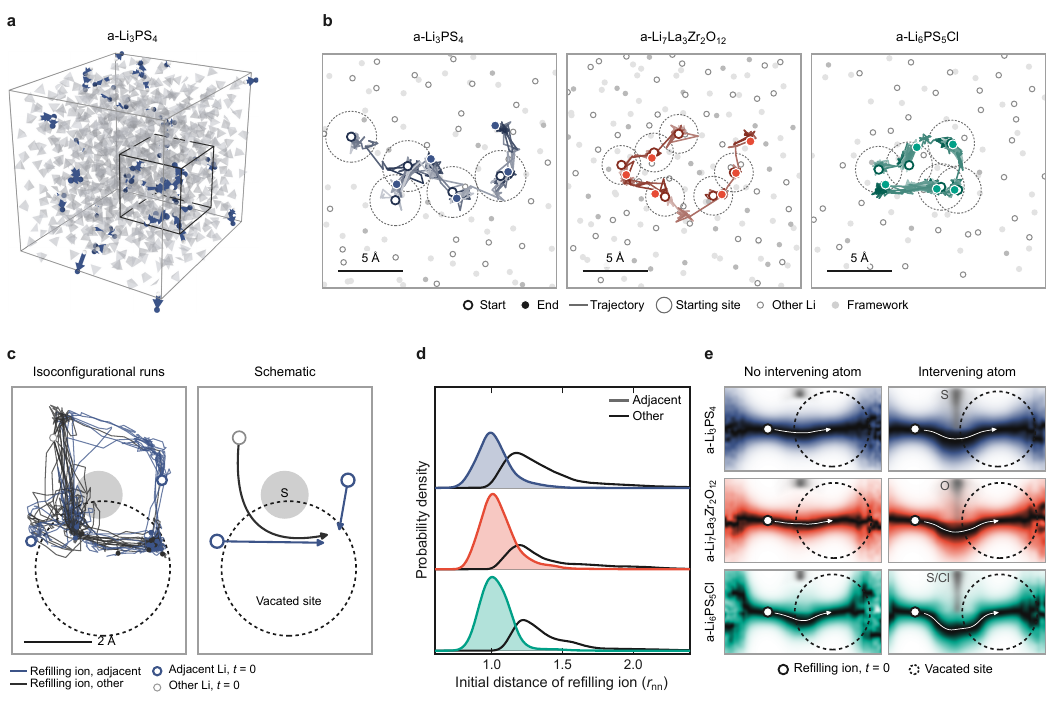}
  \caption{\textbf{Replacement strings and the origin of the refilling ions.} \textbf{a}, Strings in \LPS{} at 600~K. Arrows run from the start to the end of an interval \tstar{}, \ce{PS4} tetrahedra are grey, and the boxed region is enlarged in \textbf{b}. \textbf{b}, Longest string at one time origin in \LPS{} and \LLZO{} (600~K) and \LPSCl{} (300~K). Trajectories darken over the interval, and dashed circles (radius $\delta$) surround starting sites. \textbf{c}, Site (dashed circle, radius $\delta$) of one Li ion in \LPS{} and trajectories of the refilling ions in all runs (left), with a schematic from the same view (right). The grey disc is an S atom. \textbf{d}, Distribution of the initial distance from the refilling ion to the vacated site for ions starting at adjacent (colour) and other positions (black). \textbf{e}, Superimposed paths of refilling ions from adjacent (left, no intervening atom) or other (right, intervening atom) starting positions (open circle) into the vacated site (dashed circle, radius $\delta$). Colour shows the density of refilling ions, divided by its maximum at each point along the line between start and site. The atom nearest the midpoint of this line (initial position in grey) lies beside the direct path (left column) or obstructs it (right column).}
  \label{fig:strings}
\end{figure}

To examine whether a cooperative rearrangement also contributes, we follow Donati et al.\cite{donati1998} and select the 5\% of Li ions with the largest displacements over \tstar{}, linking two of these ions if either has moved into the initial site of the other. Strings form in both the sulfide and oxide glasses (Fig.~\ref{fig:strings}a,b), and short strings predominate (Extended Data Fig.~\ref{edfig:strings}a,b). In the isoconfigurational runs, the ion that refills a site vacated by one of the most mobile ions usually belongs to the same string as the departing ion. We refer to this exchange as a vacancy relay. The replacements in a string tend to occur within a short time of one another, although their order varies (Extended Data Fig.~\ref{edfig:strings}c). The ions in strings also retrace less of their displacement than the other mobile ions (Extended Data Fig.~\ref{edfig:regime}c), even when only sites that are vacant at \tstar{} are considered (Supplementary Note~5). Refilling alone is thus insufficient to explain the difference between the two groups, and both observations support a cooperative rearrangement.

To determine where the refilling ions originate, we identify, for every Li ion that leaves its site, the refilling ion and its position in the starting configuration. Although more than 20 Li ions lie within $2\,r_{\mathrm{nn}}$ of the site in Fig.~\ref{fig:strings}c, the refilling ions come from only three positions. In all three electrolytes, the distribution of the initial distance between the refilling ion and the site has a maximum near $r_{\mathrm{nn}}$ (Fig.~\ref{fig:strings}d). A vacated site is thus refilled by one of its nearest Li neighbours, which moves by about one Li--Li spacing, and only rarely by an ion arriving from farther away. Since this ion in turn vacates its own site, the vacant position is transferred to a neighbouring site, and a replacement string corresponds to a sequence of such transfers.

In a simple crystal lattice, the neighbours of a vacancy are equivalent, whereas in the glass some neighbours face the site directly and others are screened by framework atoms. The refilling ions start at adjacent positions, i.e., those with no other atom in between, more often than expected if all ions at a similar distance were equally likely to enter (Supplementary Note~9). Since the framework has not relaxed by \tstar{}, the neighbours with direct access to a site are largely determined by the starting configuration, while the initial velocities determine which of them enters. A screened ion may nevertheless enter by passing around the intervening atom (Fig.~\ref{fig:strings}e).

Whether a site is readily refilled is also partly determined by the starting configuration. For each composition, we establish the relation between local environment and refilling using one glass and apply it without further fitting to rank the sites in another independently prepared glass. In all three cases, the sites ranked highest are refilled most frequently (Extended Data Fig.~\ref{edfig:encoding}c), whereas the number and distances of the neighbouring Li ions alone barely distinguish these sites (Supplementary Note~8). This propensity appears to be a property of the site and its surrounding framework rather than of the supply of Li ions.

\subsection*{String topology controls charge displacement}
\begin{figure}
  \centering
  \includegraphics[width=0.757\textwidth]{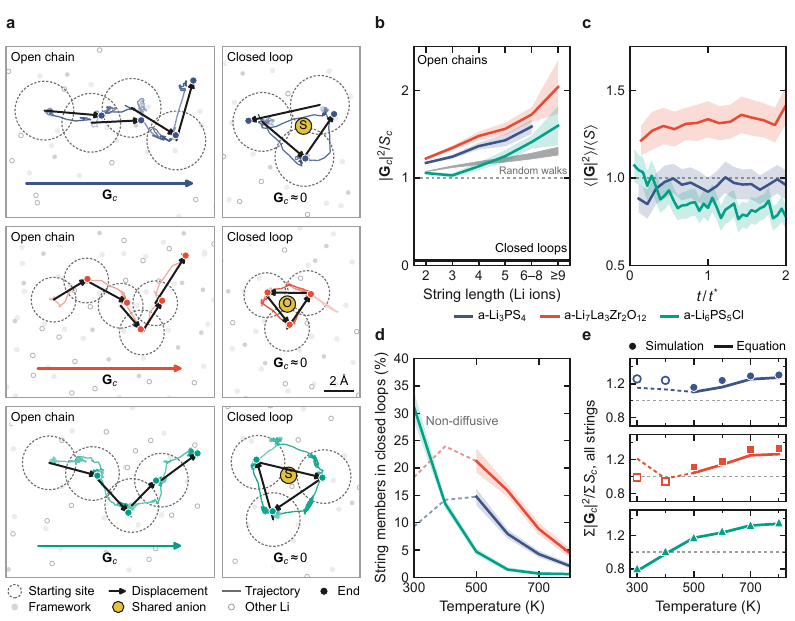}
  \caption{\textbf{Charge displacement of open chains and closed loops.} \textbf{a}, An open chain and a closed loop in each of \LPS{}, \LLZO{} and \LPSCl{} (top to bottom). Each string is drawn in the plane of the starting and end positions of its members. Other Li ions and framework atoms within 2.5~\AA{} of this plane in the starting configuration are shown in grey. S denotes a sulfide ion not bonded to phosphorus, O denotes an oxide ion, and $\mathbf G_c$ is the summed displacement of the members. \textbf{b}, Ratio of the squared summed displacement of a string to the sum of the squared displacements of its members for open chains, against the number of ions in the chain. The black line shows this ratio for closed loops. The grey band shows the range across the three electrolytes of this ratio for random walks on the same sets of Li sites. \textbf{c}, Squared collective displacement of all Li ions divided by the sum of their squared displacements in the isoconfigurational runs. \textbf{d}, Percentage of string members in closed loops in the 10~ns trajectories. \textbf{e}, The same ratio as in \textbf{b}, taken over all strings in the 10~ns trajectories. Symbols show the simulation results, and lines show the relation given in Supplementary Note~14. In \textbf{d} and \textbf{e}, dashed lines and open symbols indicate temperatures at which tracer motion is not diffusive. Coloured shading is defined in Methods.}
  \label{fig:topology}
\end{figure}

\begin{figure}[p]
  \centering
  \includegraphics[width=\textwidth]{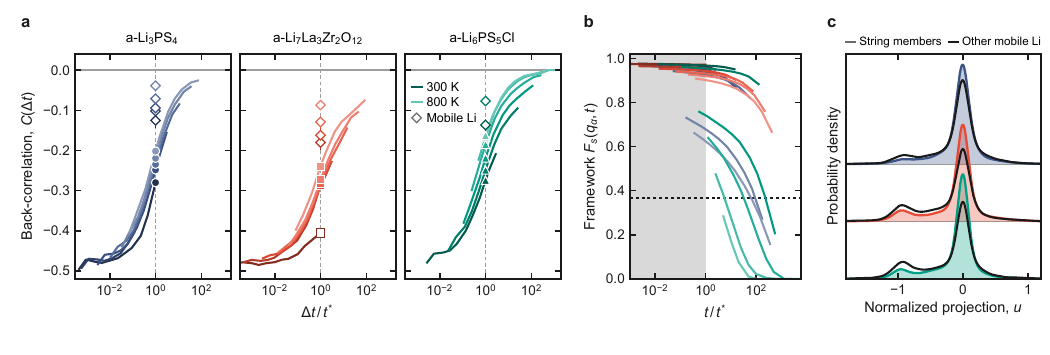}
  \caption{\textbf{Li back-correlation and framework relaxation.} \textbf{a}, Correlation $C(\Delta t)$ between successive Li displacements as a function of $\Delta t/\tstar$ for the three electrolytes at all temperatures. Darker curves correspond to lower temperatures. At $\Delta t=\tstar$, filled symbols denote all Li ions and open diamonds the 5\% most mobile ions. The open square (\LLZO{} at 300~K) represents a single time origin. \textbf{b}, Self-intermediate scattering function $F_s(q_\alpha,t)$ of the fastest-relaxing framework species in each state as a function of $t/\tstar$. Grey shading marks $t<\tstar$ and the dashed line $1/e$. \textbf{c}, Distribution of the normalized projection $u$ of the second displacement along the first for Li ions within (colour) and outside (black) strings in the mobile population (\LPS{} and \LLZO{} at 600~K, \LPSCl{} at 300~K). Error bars in \textbf{a} are defined in Methods.}
  \label{edfig:regime}
\end{figure}

\begin{figure}[p]
  \centering
  \includegraphics[width=\textwidth]{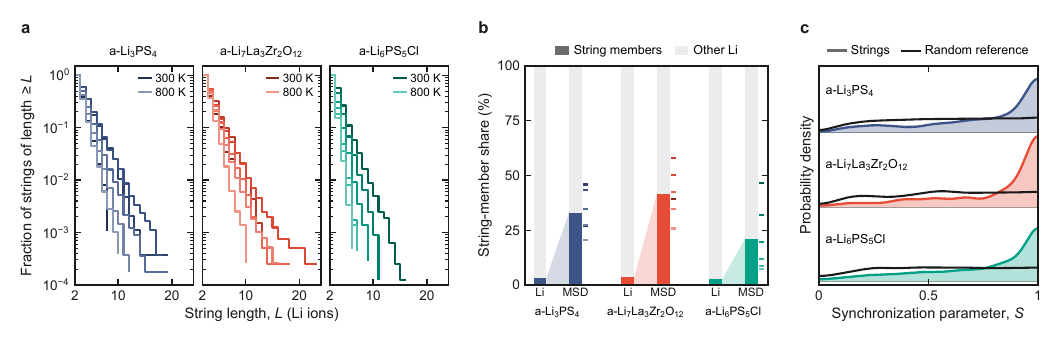}
  \caption{\textbf{Length, displacement share and timing of replacement strings.} \textbf{a}, Complementary cumulative distributions of string length $L$ (300--800~K). Curves are darker at lower temperature. \textbf{b}, Percentage of Li ions in strings (left) and their percentage contribution to the Li self mean-squared displacement at \tstar{} (right). Bars give means over temperature, and ticks mark individual temperatures. \textbf{c}, Distribution of the synchronization parameter $S$ for replacements within a string (colour) and for an equal number of replacements sampled from other strings at the same time origin (black) in \LPS{} and \LLZO{} at 600~K and \LPSCl{} at 300~K. Here $S$ is one minus the range of entry times divided by \tstar{}.}
  \label{edfig:strings}
\end{figure}

\begin{figure}[p]
  \centering
  \includegraphics[width=\textwidth]{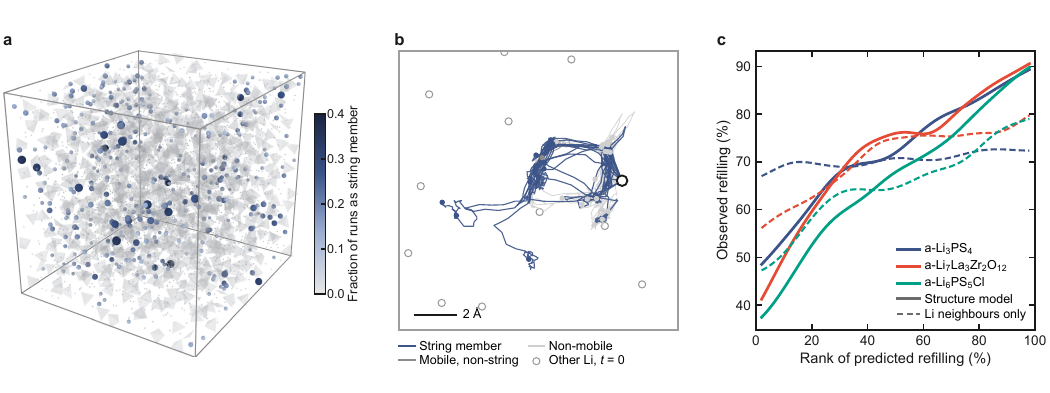}
  \caption{\textbf{Dependence of string participation and site refilling on glass structure.} \textbf{a}, Fraction of runs from a single starting configuration of \LPS{} in which each Li ion joins a string. \textbf{b}, Trajectories across these runs of the Li ion in \textbf{a} that most frequently participates in strings. \textbf{c}, Fraction of vacated sites refilled in one glass versus the rank predicted from another independently prepared glass (\LPS{} and \LLZO{} at 600~K, \LPSCl{} at 300~K).}
  \label{edfig:encoding}
\end{figure}

Whether a relay displaces charge depends on the directions in which the ions move. If the refilling ion follows the departing ion, their displacements add, and if the two ions swap sites, which is rare in all three electrolytes, they cancel. In \LPS{} and \LLZO{}, the refilling ion moves in the same general direction as the departing ion about twice as often as in the opposite direction, whereas in \LPSCl{} the two are equally frequent (Supplementary Note~5). In an open chain, each ion after the first moves close to the preceding ion's starting site, and the site vacated by the last ion is not refilled by another member (Figs.~\ref{fig:return}a and~\ref{fig:topology}a). The summed displacement of the members is approximately equal and opposite to that of a single vacancy transferred from one end of the chain to the other. In a closed loop, every member ends at the starting site of another member, and the displacements sum to nearly zero.

For each string $c$, we compare the square of the summed displacement of its members, $|\mathbf G_c|^2$, with the sum of their squared displacements, $S_c$. The ratio of the two is unity on average if the directions of the members are uncorrelated. It is close to zero for closed loops, and for open chains it exceeds unity in all three electrolytes and increases with the number of ions in the chain (Fig.~\ref{fig:topology}b). In \LPS{} and \LLZO{}, it is also well above the ratio for random walks on the same Li sites, which exceeds unity partly because a chain cannot reverse immediately (grey band in Fig.~\ref{fig:topology}b and Supplementary Note~14). Taken over all strings, the ratio is about 1.2 in these two electrolytes, where the vast majority of the string members are in open chains, and below unity in \LPSCl{}, where more than a quarter of them are in closed loops (Supplementary Table~5). A relation that contains only the refilling probability, the correlation between successive displacements in a chain, and the share of closed loops reproduces this ratio without fitting (Fig.~\ref{fig:topology}e), to within 0.03 in the isoconfigurational runs (Supplementary Note~14).

Closed loops have a distinct structural origin. In the starting configuration, the members of a closed loop of three ions are in most cases bonded to the same anion and move around it (Fig.~\ref{fig:topology}a), which is much less often the case for open chains of the same length (Supplementary Fig.~11a). In \LPSCl{}, the common anion is almost always a sulfide ion that is not bonded to phosphorus. Each of these ions is surrounded by about six Li ions, compared with about four for a chloride ion and about three for a sulfur atom of a thiophosphate group. In crystalline \ce{Li6PS5X} (X = Cl, I) with ordered anions, the Li ions are likewise arranged around the sulfide ions, and their motion is restricted to local orbits around these positions.\cite{morgan2021} We suggest that the loops observed here are the counterpart of these orbits in the glass.

\begin{figure}[p]
  \centering
  \includegraphics[width=\textwidth]{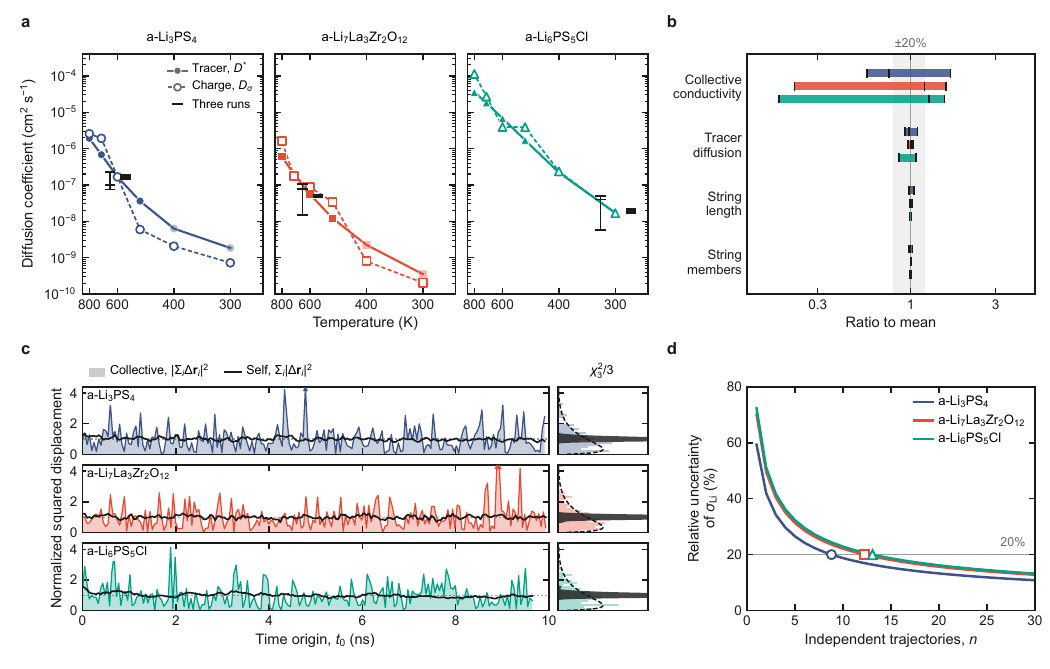}
  \caption{\textbf{Precision of the collective displacement.} \textbf{a}, Tracer ($D^*$) and charge ($D_\sigma$) diffusion coefficients from 10~ns trajectories. The temperature axis is linear in $1/T$. Short black lines show three runs with different initial velocities. Light-coloured symbols indicate non-diffusive tracer motion. \textbf{b}, Collective conductivity, tracer diffusion coefficient, string length \Lw{} and fraction of Li ions in strings across these three runs, each normalized by its mean. \textbf{c}, Collective and self squared displacements over \tstar{} versus time origin, each normalized by its trajectory mean, with their distributions and the $\chi^2_3/3$ density (dashed) on the right. \textbf{d}, Relative uncertainty of $\sigma_{\mathrm{Li}}$ from $n$ independent trajectories.}
  \label{edfig:precision}
\end{figure}

Ionic conductivity depends on the collective displacement of all Li ions, $\mathbf G$. Since $|\mathbf G|^2$ fluctuates strongly along a single trajectory,\cite{molinari2021} we average it over several hundred isoconfigurational runs\cite{widmercooper2004,widmercooper2007} (Extended Data Fig.~\ref{edfig:precision} and Supplementary Note~10). The string members make up less than 5\% of the Li ions, yet they account for about two-fifths of $\langle|\mathbf G|^2\rangle$ (Supplementary Fig.~11b), and the charge they displace is largely retained during the next interval (Supplementary Note~12). For all Li ions together, the squared collective displacement over \tstar{} exceeds the sum of the squared displacements of the individual ions by about one-third in \LLZO{} and is about one-fifth smaller in \LPSCl{}, and the two do not differ measurably in \LPS{}. These relations persist beyond \tstar{} (Fig.~\ref{fig:topology}c).

\begin{figure}[p]
  \centering
  \includegraphics[width=\textwidth]{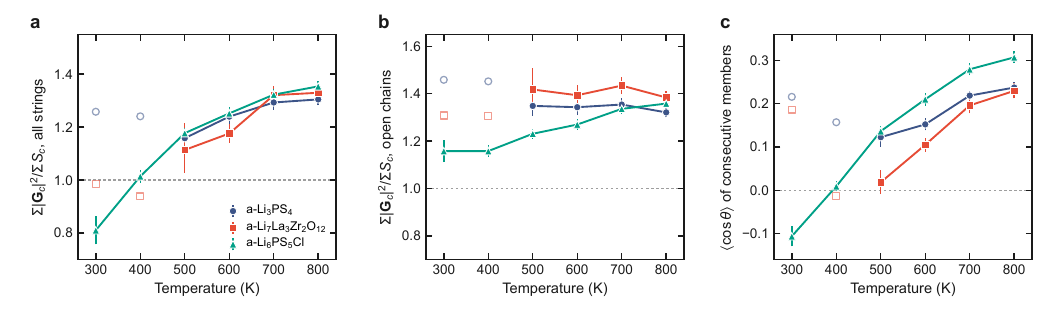}
  \caption{\textbf{Geometry of replacement strings in the 10~ns trajectories.} \textbf{a}, Squared summed displacement of the strings relative to the sum of the squared displacements of their members. \textbf{b}, The same for open chains. \textbf{c}, Mean cosine of the angle between the displacement of a string member and that of the member that ends in its starting site. Error bars are defined in Methods, and open symbols denote temperatures at which tracer motion is not diffusive.}
  \label{edfig:topology}
\end{figure}

In each electrolyte, the fraction of string members in closed loops decreases on heating (Fig.~\ref{fig:topology}d). In \LPSCl{}, it falls from about 30\% to below 1\%, and the cross term within strings changes from negative to positive (Fig.~\ref{fig:topology}e and Extended Data Fig.~\ref{edfig:topology}). The reciprocal of the ratio in Fig.~\ref{fig:topology}c approaches the Haven ratio at long times. Evaluated over \tstar{}, this reciprocal rises from about 0.8 to about 1.2 on cooling (Supplementary Note~10).

\section*{Discussion}
By following the same Li ion from the same initial structure, we find that it returns less often when a neighbouring ion occupies its former site. Static disorder alone would not produce this difference. Backward motion in these glasses is therefore at least partly a many-body effect, consistent with the jump relaxation model and the concept of mismatch and relaxation.\cite{funke1990,funke1993,funke2002} These concepts describe the response of the surrounding ions on average. Here one component of this response is identified as a single event, in which a nearest neighbour enters the vacated site and shifts the vacancy away from the departing ion, as when a second atom jumps into a vacancy in a crystal. Site exclusion alone, in which an occupied site is not available to a second ion, could produce this dependence.

Where relays occur nevertheless depends on the static structure. Since a site typically has several Li neighbours within reach, we suggest that the sites differ mainly in how favourable they remain for a Li ion once the original occupant has left. Such a site would attract the ion that has just left it as well as its neighbours, so that the departing ion and its neighbours compete for the same position. Refilling would then remove the site to which the departing ion would otherwise tend to return. In \LPSCl{}, for the same actual occupancy, ions leaving sites with a higher predicted probability of refilling retrace more of their displacement, consistent with this view (Supplementary Note~8).

The decrease of $\langle|\mathbf G(t)|^2\rangle/t$ with time is the counterpart in the time domain of the frequency dependence of the conductivity.\cite{funke1993,sidebottom2009} Up to \tstar{}, most of this decrease comes from ions that are found at their starting sites at \tstar{}, having vibrated about these sites or returned to them. The open chains contribute little to the decrease, and their share of the squared collective displacement grows with time (Supplementary Note~14). The decay of this quantity thus reflects mainly bounded motion and returns, whereas the strings carry a large part of the displacement that is retained.

For equal jump lengths, the Haven ratio equals the tracer correlation factor divided by the charge correlation factor.\cite{murch1989} A vacancy relay affects both factors. The refilling of the vacated site is associated with less backward motion of the departing ion, which corresponds to a larger tracer correlation factor. In an open chain, the displacements of successive ions also point in similar directions, and the chain displaces more charge than its members would if they moved independently. The relation that reproduces this displacement contains, for open chains, the expression for the tracer correlation factor in diffusion by vacancies in crystals,\cite{compaan1956,murch1989} with a positive correlation between successive members of a chain in place of the negative correlation between successive jumps of an atom (Supplementary Note~14). A closed loop contributes the full squared displacement of each member to the mean-squared displacement, but the displacement vectors cancel. Strings of the same length can therefore differ greatly in their contributions to the conductivity, and the proportion of open chains and closed loops affects the Haven ratio.

Isolated anions surrounded by several Li ions act as loop centres that localize correlated motion, and they may play the same role in other mixed-anion conductors. For glassy \ce{Li6PS5Cl}, the rising fraction of string members in closed loops on cooling implies that the Haven ratio should increase (from about 0.8 to 1.2 in the simulations), i.e., the product of conductivity and temperature should decrease more steeply than the tracer diffusion coefficient. This prediction can be tested by comparing the temperature dependence of the tracer diffusion coefficient, measured by pulsed-field-gradient nuclear magnetic resonance, with that of the conductivity, measured by impedance spectroscopy.

The two sulfide glasses and the oxide glass show the same behaviour despite their different frameworks. The reduced return to refilled sites and the contrast between open chains and closed loops are also found in lithium silicate glasses described by classical pair potentials (Supplementary Note~15). The comparison of the same particle with its site refilled or vacant can also be applied to the strings formed in supercooled liquids\cite{donati1998,gebremichael2004} and to the strings\cite{xu2012,annamareddy2017} and concerted migration\cite{jalem2013,he2017} in crystalline superionic conductors.

The probability that a vacated site is refilled and the fraction of string members in closed loops can serve as order parameters for correlated transport and, with the migration barrier, be used to compare ionic conductors. Both are obtained from the trajectories of the ions without prior knowledge of the distribution of sites, and they can be evaluated for any material that conducts by hopping.

\bibliographystyle{naturemag}
\bibliography{references}

\section*{Methods}

\subsection*{Systems and potentials}
For each composition, we investigated two glasses prepared in separate melt-quench
simulations (Supplementary Table 1). We described the interatomic interactions using
Deep Potential models\citemethods{zhang2018dp,zhang2018se} with the smooth two-body embedding
descriptor (se\_e2\_a). The \LPS{} and \LLZO{} models use previously reported network
architectures,\citemethods{chen2025,you2024} and the \LPSCl{} model is a local-descriptor model
distilled from a pre-trained sulfide potential.\citemethods{wang2025} Training settings and
force errors relative to density functional theory are given in Supplementary Note 1.
The analysis of refilling and strings in lithium silicate glasses is given in
Supplementary Note 15.

\subsection*{Glass preparation}
The \LPS{} glass was prepared by melting and quenching a $\beta$-\ce{Li3PS4}
supercell at zero pressure (0.5~fs time step, 100~ps at 1500~K, quench to 300~K at
2.5~K\,ps$^{-1}$), as previously reported,\citemethods{chen2025} with an earlier version of the
potential. For \LPSCl{} glass, we used the production potential and a 1~fs
time step. We heated a crystalline supercell at 1500~K for 10~ps in the NVT ensemble
and then for 100~ps in the NPT ensemble at 0~bar. We quenched the melt to 300~K at
1~K\,ps$^{-1}$ under NPT conditions and equilibrated it for 100~ps each in the NPT
and NVT ensembles at 300~K. The same procedure was used for the \LLZO{} glass
with a melting temperature of 3000~K.
For the second glass of each composition, we used the same schedule with the production potential and a new random seed. Each glass lost the memory of its starting
structure during the melt (Supplementary Note 1).

\subsection*{Molecular dynamics}
We carried out the production MD simulations using LAMMPS\citemethods{thompson2022} with
DeePMD-kit\citemethods{wang2018deepmdkit,zeng2023} in the NVT ensemble with a
Nos\'e--Hoover thermostat\citemethods{nose1984,hoover1985} (damping time 0.1~ps) and a 1~fs
time step. Velocities were drawn from a Gaussian distribution with zero total linear
and angular momentum. For each of the three electrolytes, we equilibrated one glass for 100~ps at each
temperature (300, 400, 500, 600, 700, and 800~K) and collected trajectories for 10~ns. We included the higher temperatures to improve
the sampling of Li motion in \LPS{} and \LLZO{}, where \tstar{} is on the order
of nanoseconds at room temperature (Supplementary Table 2). We saved the positions
of the Li ions every 1~ps and the positions of all atoms every 5~ps. We repeated
the simulations of \LPS{} and \LLZO{} at 600~K and of \LPSCl{} at 300~K with three new sets of
initial velocities.

\subsection*{Dynamic heterogeneity and strings}
The non-Gaussian parameter was evaluated as $\alpha_2(t) = 3\langle\Delta
r^4\rangle/(5\langle\Delta r^2\rangle^2) - 1$,\citemethods{rahman1964} with \tstar{}
defined as the lag of its maximum (Supplementary Note 2, Supplementary Table 2 and
Supplementary Fig.~1). At each of up
to 200 evenly spaced time origins $t_0$, the $N_{\mathrm{m}} =
\mathrm{round}(0.05N_{\mathrm{Li}})$ Li ions with the largest displacements over
$[t_0, t_0+\tstar]$ were selected.\citemethods{kob1997} Two selected ions $i$ and $j$ were
linked when $\min(|\mathbf{r}_i(t_0+\tstar)-\mathbf{r}_j(t_0)|,
|\mathbf{r}_j(t_0+\tstar)-\mathbf{r}_i(t_0)|) < \delta = 0.6\,r_{\mathrm{nn}}$
(minimum image), where $r_{\mathrm{nn}}$ is the median nearest Li--Li distance. We
identified connected groups of at least two ions as strings\cite{donati1998} and
calculated the ion-weighted mean string length as $\Lw = \sum L^2/\sum L$, where $L$ is the
number of ions in a string.

\subsection*{Isoconfigurational ensembles}
To separate the influence of the initial structure from that of the initial velocities,
we performed many runs from identical atomic coordinates, each with newly drawn
velocities.\cite{widmercooper2004} Such isoconfigurational ensembles have previously
been used to identify mobile-ion sites in glasses.\citemethods{balbuena2022} For each glass,
the starting configurations were the frames of one trajectory at 1, 3, 5, 7, and 9~ns
(Supplementary Note 1). From each of them, we started 30 runs (40 for \LLZO{}) without
further equilibration. The runs were performed at 600~K for \LPS{} and \LLZO{} and at
300~K for \LPSCl{}. At these temperatures, \tstar{} is longer than the 5~ps over which
we averaged the Li positions, yet short enough for a 10~ns trajectory to accommodate
many pairs of nonoverlapping intervals. One \LPSCl{} glass was also studied at 400~K.
Each run covers at least two consecutive intervals of duration \tstar{}, for which we
used 90, 70, and 360~ps in \LPS{}, \LLZO{}, and \LPSCl{}, respectively, and 40~ps in
\LPSCl{} at 400~K (Supplementary Table 1). For \LLZO{}, which has the smallest cell, five runs in
a cell twice as long in each direction gave the same probabilities of return and the same
fraction of string members in closed loops within the uncertainties (Supplementary Note~1).
Unless stated otherwise, we evaluated each
quantity from all runs of a starting configuration and averaged it over the five
configurations of a glass and then over the two glasses. Errors, error bars, and shading
represent 95\% confidence intervals, obtained by omitting one run at a time (jackknife
method)\citemethods{efron1981} or, for single trajectories, by resampling blocks of time origins
(bootstrap method). They do not include the variation between glasses.

\subsection*{Capture timing}
To examine whether the replacements in a string occur close together in time, we determined when each replacing ion
last entered the region within $\delta$ of the replaced ion's starting position before the
end of the interval. For
strings with at least two replacements, the synchronization parameter is one minus the
range of these entry times in units of \tstar{}. As a reference, we drew the same number
of entry times at random from the other strings at the same time origin (Supplementary
Note 3 and Supplementary Fig.~3). The curves in Extended Data Fig.~2c are Gaussian
kernel density estimates.

\subsection*{Framework relaxation and Li back-correlation}
To assess the relaxation of the framework, we evaluated the self-intermediate scattering
function
\begin{equation*}
  F_s(q_\alpha,t) = \left\langle
  \frac{\sin(q_\alpha|\Delta\mathbf{r}_i(t)|)}{q_\alpha|\Delta\mathbf{r}_i(t)|}
  \right\rangle_{i\in\alpha,\,\mathrm{origins}}
\end{equation*}
of each framework species $\alpha$ at $q_\alpha = 2\pi/r_\alpha$, where $r_\alpha$ is
the median nearest same-species distance. The correlation between successive
displacements of the Li ions is $C(\Delta t) =
\sum\mathbf{a}\cdot\mathbf{b}/\sum|\mathbf{a}|^2$, where $\mathbf{a}$ and $\mathbf{b}$
are the displacements of an ion over two consecutive intervals of duration $\Delta t$
and the sums run over ions and time origins. For the most mobile ions, the top 5\% by
$|\mathbf{a}|$ at each origin were selected after a centred 5~ps moving average of the
positions (Supplementary Note 4 and Supplementary Fig.~4).

\subsection*{Return and refilling}
To determine how refilling affects the motion of a departing ion, we followed each Li
ion over the first two intervals of the isoconfigurational runs. The initial site of an
ion is its position in the starting configuration, and all positions at \tstar{} and
$2\tstar$ are centred 5~ps means. We classified an ion as departing if it lay farther
than $\delta$ from its initial site at \tstar{} and counted a return if it lay within
$\delta$ of this site at $2\tstar$. The site is refilled if another Li ion lies within
$\delta$ of it at \tstar{} (minimum image) and vacant otherwise. The same ion leaves the
same site in several runs, with the site refilled in some and vacant in others. The
difference between its return probabilities in these two groups of runs therefore does
not depend on differences in local structure between sites. We averaged this difference
over all ions for which both cases occur (Supplementary Table 3).

We measured the motion along the first hop by the normalized projection $u =
\mathbf{a}\cdot\mathbf{b}/|\mathbf{a}|^2$ (negative for backward motion), where
$\mathbf{a}$ and $\mathbf{b}$ are the displacements of the ion over the first and second
intervals. For each starting configuration, we fitted
\begin{equation}
  u_{is} = \mu_i + \beta\,O_{is} + \gamma\,|\mathbf a_{is}| + \lambda\,J_{is} + \varepsilon_{is}
  \label{eq:relay}
\end{equation}
by ordinary least squares. The indices $i$ and $s$ denote the ion and the run,
respectively, and $O=1$ if the site is refilled and $O=0$ if it is vacant. The ion fixed
effect $\mu_i$ accounts for differences among ions in the starting configuration, and
$J$ indicates whether the ion ended the first interval within $\delta$ of another ion's
starting position. Positive values of $\beta$ correspond to less backward motion along
the first hop when the site is refilled. We analysed both the 5\% most mobile ions,
i.e., the $\mathrm{round}(0.05N_{\mathrm{Li}})$ ions with the largest displacements over
the first interval, and all departing ions. The residence of the refilling ions, the
effect of shifting the second interval, and an analysis of \LPS{} with a fixed
displacement threshold are described in Supplementary Notes 5 and 7.

To test whether refilling itself suppresses return, we repeated some of the
isoconfigurational runs from the same initial positions and velocities while excluding
other Li ions from selected sites. A repulsive potential centred on each of these sites,
equal to $10\,k_{\mathrm{B}}T$ at a distance $\delta$, acted on all Li ions except the
original occupants of the selected sites, so that it did not directly affect the
departure or return of these occupants. We selected sites whose ions had left by
\tstar{} in 10--50\% of the runs without repulsion and counted returns as defined above.
The selection of the sites is described in Supplementary
Note 5.

For the maps in Fig.~1e--g, the positions of the 5\% most mobile ions at $2\tstar$
relative to their starting sites were projected onto a plane containing the first-hop
direction, folded about this direction, and smoothed with a Gaussian kernel
(Supplementary Note 5). To compare return and refilling across temperatures, we applied
the same definitions and equation~(\ref{eq:relay}) to single trajectories, using
different time origins instead of different runs. The time origins were spaced so that
successive pairs of intervals shared no frames (Supplementary Note 6).

\subsection*{Refilling predicted from structure}
To examine to what extent the starting configuration determines whether a vacated site
is refilled, we predicted the refill probability from the local environment of the site.
For each electrolyte, we fitted a logistic regression model for $O$ to one glass and
applied it without refitting to an independently prepared glass. The model describes
each site by the numbers and distances of the neighbouring Li ions, the radial
distribution of each element around the site, and the clearances of the channels to the
nearest Li ions. A model using only the numbers and distances of the neighbouring Li
ions served for comparison. For Extended Data Fig.~3c, sites vacated in at least two
runs were ranked within each starting configuration by their predicted refill
probability $\hat p$, and the observed refill fraction was estimated by Gaussian kernel
regression on this rank. We also calculated the fraction of the configuration-dependent
variance in refilling that each model explains. To separate the propensity of a site for
refilling from the effect of actual refilling in \LLZO{} and \LPSCl{}, we regressed $u$
for all departing ions on $\hat p$ with and without $O$. The features, the explained
variance, and the regressions are defined in Supplementary Note 8.

\subsection*{Local Li environment}
To determine where the refilling ions originate, we identified, for every departing ion
whose site was refilled, the nearest other Li ion within $\delta$ of this site at
\tstar{} and its position in the starting configuration. We regarded two Li positions in
the starting configuration as adjacent if the sphere having the line joining them as its
diameter contained no other atom. We compared the fraction of refilling ions from
adjacent positions with the fraction expected if all Li ions in the same radial shell
were equally likely to enter, using shells with outer radii of 1.0, 1.5, and
$2.0\,r_{\mathrm{nn}}$ (Supplementary Note 9). The curves in Fig.~2d are Gaussian kernel
density estimates of the initial distance of the refilling ion from the vacated site. To
show how refilling ions enter the site (Fig.~2e), we translated, rotated, and scaled their paths
to a common starting position and vacated site, placing the other atom
initially closest to the midpoint on the same side.

\subsection*{Collective transport}
Assigning a charge $e$ to each Li ion, we used the sum of the Li displacements
$\mathbf{G}(t) = \sum_i [\mathbf{r}_i(t)-\mathbf{r}_i(0)]$ to calculate the Li
conductivity from
\begin{equation}
  \sigma_{\mathrm{Li}} = \frac{e^2}{6Vk_{\mathrm{B}}T}
  \lim_{t\to\infty}\frac{\mathrm{d}}{\mathrm{d}t}\left\langle|\mathbf{G}(t)|^2\right\rangle
  \label{eq:helfand}
\end{equation}
where $V$ is the cell volume.\citemethods{helfand1960,kubo1957} Slopes of the collective
and tracer mean-squared displacements were fitted over a common late-time window
chosen from the tracer data (Supplementary Fig.~8). The Haven ratio is
$H_R = \sigma_{\mathrm{NE}}/\sigma_{\mathrm{Li}} = D^*/D_\sigma$, where the
Nernst--Einstein conductivity $\sigma_{\mathrm{NE}}$ is computed from the tracer
diffusion coefficient $D^*$, and the charge diffusion coefficient $D_\sigma$ is defined
by $\sigma_{\mathrm{Li}} =
N_{\mathrm{Li}}e^2D_\sigma/(Vk_{\mathrm{B}}T)$.\cite{murch1982} The distributions of the squared displacements
over time origins and the Haven ratios of the single trajectories are shown in
Supplementary Figs~7 and~9. The relation between string length and conductivity is
described in Supplementary Note 11 and Supplementary Fig.~10.

\subsection*{Charge displacement of strings}
To quantify the contribution of strings to charge transport, we divided the Li ions in
each interval into string members ($s$), mobile ions outside strings ($n$), and all
other Li ions ($o$). For class $A$, $\mathbf{G}_A$ and $S_A$ denote the sum of the
displacements $\Delta\mathbf{r}_i$ and the sum of their squares, and $\mathbf{G}$ and
$S$ the corresponding sums over all Li ions. The share of the squared collective
displacement carried by class $A$ is
\begin{equation}
  \pi_A = \frac{\sum\mathbf{G}_A\cdot\mathbf{G}}{\sum|\mathbf{G}|^2}
  \label{eq:share}
\end{equation}
with the sums running over all intervals of all runs from a starting configuration, so
that $\pi_s + \pi_n + \pi_o = 1$. With the cross terms $X_A =
\mathbf{G}_A\cdot\mathbf{G} - S_A$, which sum to $|\mathbf{G}|^2 - S$, we compared the
string members with the other mobile ions by calculating the string excess
\begin{equation}
  \Delta = \frac{\sum X_s - R_n\sum S_s}{\sum S},
  \qquad R_n = \frac{\sum X_n}{\sum S_n}
  \label{eq:delta}
\end{equation}
for each starting configuration (Supplementary Notes 12 and 13 and Supplementary Figs~12
and~13).

To classify the strings by their topology, we considered the directed replacements in
each string. A directed replacement runs from ion $j$ to ion $i$ when $j$ ends the
interval within $\delta$ of the starting position of $i$. A string is a closed loop when
each of its members has exactly one incoming and one outgoing replacement, an open chain
when its replacements form a single directed path, and branched otherwise. With
$\mathbf{G}_c$ and $S_c$ as the corresponding sums over the members of string $c$, we
report the ratio $\sum_c|\mathbf{G}_c|^2/\sum_c S_c$. Its relation to refilling and
closed loops is given in Supplementary Note 14. Along the 10~ns trajectories, we
evaluated the same quantities at each time origin.

To identify the anions around which closed loops form, we considered an anion as bonded
to a Li ion when their distance in the starting configuration was smaller than the first
minimum of the corresponding radial distribution function. Sulfur atoms without a P atom
within 2.6~\AA{} were counted as sulfide ions not bonded to phosphorus (Supplementary
Note 12).

\section*{Data availability}
The glass structures, starting configurations, and LAMMPS input files are available via Zenodo at \url{https://doi.org/10.5281/zenodo.25644432}.

\bibliographystylemethods{naturemag}
\bibliographymethods{references}

\section*{Acknowledgements}
The authors acknowledge the Comet HPC facility at Newcastle University and the Mary Coombs system at the STFC Hartree Centre for providing computational resources.

\section*{Author contributions}
Z.C. and J.A.D. conceived the study. Z.C. developed the methodology and software, carried out the simulations and analysis, prepared the figures and wrote the original draft. J.A.D. supervised the work, acquired funding, and reviewed and edited the manuscript.

\section*{Competing interests}
The authors declare no competing interests.

\section*{Additional information}
\textbf{Correspondence} and requests for materials should be addressed to Zhimin Chen (zhimin.chen-2@manchester.ac.uk) or James A. Dawson (james.dawson@manchester.ac.uk).

\clearpage
\extendeddata

\end{document}


\maketitle

\noindent\textbf{Contents}\par\smallskip
\noindent\begin{tabular}{@{}p{0.86\textwidth}r@{}}
Supplementary Note 1. Potentials and simulations (Supplementary Table~\ref{tab:systems}) & \pageref{sec:potentials} \\
Supplementary Note 2. State parameters and single-trajectory results (Supplementary Table~\ref{tab:states}, Supplementary Fig.~\ref{fig:heterogeneity}) & \pageref{sec:states} \\
Supplementary Note 3. Replacement strings and capture timing (Supplementary Figs~\ref{fig:strings-origins} and \ref{fig:temporal}) & \pageref{sec:strings} \\
Supplementary Note 4. Framework relaxation and Li back-correlation (Supplementary Fig.~\ref{fig:relaxation}) & \pageref{sec:host} \\
Supplementary Note 5. Site refilling and Li return (Supplementary Table~\ref{tab:relay-glasses}, Supplementary Fig.~\ref{fig:relay-detail}) & \pageref{sec:relay} \\
Supplementary Note 6. Occupancy coefficient across temperature (Supplementary Table~\ref{tab:relay-temperature}, Supplementary Fig.~\ref{fig:return-temperature}) & \pageref{sec:relaytemp} \\
Supplementary Note 7. Fixed-threshold isoconfigurational analyses & \pageref{sec:threshold} \\
Supplementary Note 8. Refilling predicted from structure & \pageref{sec:refill} \\
Supplementary Note 9. Local Li environment and refilling & \pageref{sec:local} \\
Supplementary Note 10. Collective displacement and ionic conductivity (Supplementary Figs~\ref{fig:precision-detail}--\ref{fig:haven}) & \pageref{sec:dynamics} \\
Supplementary Note 11. String length and conductivity in single trajectories (Supplementary Fig.~\ref{fig:predicted-conductivity}) & \pageref{sec:tests} \\
Supplementary Note 12. Charge displacement carried by strings (Supplementary Table~\ref{tab:string-geometry}, Supplementary Fig.~\ref{fig:string-shares}) & \pageref{sec:charge} \\
Supplementary Note 13. String excess in the isoconfigurational ensembles (Supplementary Figs~\ref{fig:string-excess} and \ref{fig:iso-detail}) & \pageref{sec:iso} \\
Supplementary Note 14. Refilling, closed loops and string displacement (Supplementary Table~\ref{tab:relation}, Supplementary Fig.~\ref{fig:relation}) & \pageref{sec:relation} \\
Supplementary Note 15. Refilling and strings in lithium silicate glasses (Supplementary Table~\ref{tab:silicates}, Supplementary Fig.~\ref{fig:silicates}) & \pageref{sec:silicates} \\
\end{tabular}

\section{Potentials and simulations}\label{sec:potentials}

\textbf{Potentials.} All three potentials are Deep Potential models with the
se\_e2\_a descriptor and a 6.0~\AA{} cutoff. The \LLZO{} model uses the network
architecture and training settings of the original publication,\cite{you2024} which
reports force and energy root-mean-square errors below 200~meV\,\AA$^{-1}$ and
4~meV\,atom$^{-1}$, respectively. The \LPS{} model uses the network architecture from a
previous study,\cite{chen2025} with a 6.0~\AA{} cutoff and $10^{7}$ training steps, compared
with 6.5~\AA{} and $6\times10^{6}$ steps in that study, which validated the glass
structure against ab initio molecular dynamics and scattering data. The \LPSCl{}
model is a local-descriptor model ($4\times10^{5}$ training steps) distilled from
the pre-trained DPA-SSE potential.\cite{wang2025} The pre-trained model
has test mean absolute errors of 1.58~meV\,atom$^{-1}$ for energy and
30.28~meV\,\AA$^{-1}$ for force, and no separate errors are reported for the
distilled model. The \LPS{} model was trained with a virial term and the \LLZO{} and
\LPSCl{} models without one.

\textbf{Comparison with density functional theory.} We compared the atomic forces from the three
potentials with those from density functional theory (DFT) in glass configurations. For each
electrolyte, we prepared a smaller glass (128, 192, and 104 atoms for \LPS{}, \LLZO{}, and \LPSCl{},
respectively) with the production potential and the melt--quench schedule of the large glasses, and
took two configurations 25~ps apart at 600, 600, and 300~K. For \LPS{}, we used CP2K\cite{kuhne2020}
with the PBE functional\cite{perdew1996} and the D3 dispersion correction\cite{grimme2010} (500~Ry
density cutoff, $\Gamma$ point). For \LLZO{} (spin-polarized) and \LPSCl{}, we used
VASP\cite{kresse1996} with the projector-augmented-wave method\cite{kresse1999} and the PBE
functional (plane-wave cutoffs of 500 and 600~eV, $k$-point spacings of 0.25 and 0.30~\AA$^{-1}$).
The root-mean-square errors of the force components are 139, 194, and 162~meV\,\AA$^{-1}$ for all
atoms and 103, 74, and 89~meV\,\AA$^{-1}$ for Li. The error for \LLZO{} is within the
200~meV\,\AA$^{-1}$ given in the original publication.\cite{you2024}

\textbf{Glasses and simulations.} Supplementary Table~\ref{tab:systems} lists the atom counts, cells, and densities of each glass, together with the temperature, interval, number of runs per starting configuration, and run length of the isoconfigurational ensembles. Glass preparation and molecular dynamics protocols
are detailed in Methods. The \LLZO{} glass used for the 10~ns trajectories followed the same melt--quench schedule and 1~fs time step as the other glasses
except for a 3000~K melt temperature. Production NVT runs use a Nos\'e--Hoover
thermostat with 0.1~ps damping and a 1~fs time step for 100~ps of equilibration
followed by 10~ns of production. Unwrapped Li coordinates are saved every 1~ps and
all-atom coordinates every 5~ps.

\begin{table}
\caption{\textbf{Simulation cells and isoconfigurational ensembles.}}
\label{tab:systems}
\footnotesize
\setlength{\tabcolsep}{3pt}
\begin{tabular*}{\textwidth}{@{\extracolsep{\fill}}lcccrrrc@{}}
\toprule
system & atoms (Li) & cell (\AA{}) & \begin{tabular}[b]{@{}c@{}}density\\(g\,cm$^{-3}$)\end{tabular} & \begin{tabular}[b]{@{}c@{}}$T$\\(K)\end{tabular} & \begin{tabular}[b]{@{}c@{}}interval\\(ps)\end{tabular} & runs & \begin{tabular}[b]{@{}c@{}}run length\\(ps)\end{tabular} \\
\midrule
\LPS & 6,144 (2,304) & $53.14\times49.04\times50.33$ & 1.751, 1.733 & 600 & 90 & 30 & 500, 200 \\
\LLZO & 5,184 (1,512) & $41.17\times41.17\times39.50$ & 4.499, 4.496 & 600 & 70 & 40 & 160 \\
\LPSCl & 6,500 (3,000) & $51.86\times51.86\times51.86$ & 1.597, 1.592 & 300 & 360 & 30 & 740 \\
 & & & & 400\textsuperscript{\emph{a}} & 40 & 30 & 100 \\
\bottomrule
\end{tabular*}

\smallskip
\raggedright\scriptsize
Cell, edge lengths of the glass used for the 10~ns trajectories; density and run length, values for this glass followed by those for the other glass (single value when identical in both glasses). Runs, number of isoconfigurational runs per starting configuration, with five starting configurations per glass. \textsuperscript{\emph{a}}Only the glass used for the 10~ns trajectories.
\end{table}

\textbf{Independently prepared glasses and isoconfigurational runs of \LLZO{} and \LPSCl.} The other \LLZO{} glass was prepared by re-melting the glass used for the 10~ns trajectories, and the other \LPSCl{} glass by melting the initial crystalline supercell again, in both cases with new initial velocities (Methods). Each of the resulting glasses lost the memory of its starting
structure during the melt. Over the first 110~ps, the mean-squared displacement of
every framework species, after removal of isotropic box scaling, exceeded
$(2r_\alpha)^2$, where $r_\alpha$ is the median nearest same-species distance of the
starting structure. The displacements were 860, 694, and 1170~\AA$^2$ for La, Zr,
and O, against $(2r_\alpha)^2$ of 53.5, 47.0, and 32.4~\AA$^2$, and 425, 519, and
812~\AA$^2$ for P, S, and Cl, against 211.3, 45.1, and 211.3~\AA$^2$. In the other \LPS{} glass, non-affine P and S displacements during the 1500~K hold showed that
the framework likewise lost memory of the starting structure, and the residual
$\beta$-phase Bragg intensity had also disappeared. The starting configurations were taken from the 10~ns trajectory at the same temperature for one glass and from a 9~ns NVT trajectory that followed 100~ps of thermalization for the other glass. We started each
isoconfigurational run from a saved configuration with new Maxwell--Boltzmann
velocities and no further equilibration. The thermostat, time step, and intervals
between saved frames were the same as in the production runs.

\textbf{Size of the simulation cell.} \LLZO{} has the smallest cell of the three electrolytes. To
examine the influence of cell size, we took the five starting configurations from the 10~ns trajectory, doubled them in each direction, and performed one run of 160~ps at 600~K from each, with newly drawn velocities. The doubled
cell contains 41,472 atoms (12,096 Li) and has edges of 82.3, 82.3, and 79.0~\AA{}. For each
configuration, the eight subcells start from the same coordinates as the 40 runs in the original cell
and differ from them only in the boundary conditions. The probability of return is $31.0 \pm 2.7$\% if
the site is vacant at \tstar{} and $17.0 \pm 1.7$\% if it is refilled, compared with $30.6 \pm 1.1$\%
and $15.8 \pm 0.7$\% in the original cell. Closed loops contain $16.9 \pm 2.2$\% of the string members,
compared with $16.3 \pm 0.9$\%.
For the doubled cell, the errors were obtained by omitting one subcell at a time. In the
isoconfigurational runs of the three electrolytes, no loop closes across the periodic boundaries, and
the members of a closed loop are separated by at most 35\% of the shortest cell edge. Only 18 of the
21,897 open chains span more than half of this edge.

\section{State parameters and single-trajectory results}\label{sec:states}

For each composition and temperature, Supplementary Table~\ref{tab:states} gives the peak
time \tstar{}, string statistics, and transport coefficients from one
trajectory. The collective conductivity $\sigma_{\mathrm{Li}}$ and the Haven ratio $H_R$ do not converge within a single 10~ns trajectory, and their values in Supplementary Table~\ref{tab:states} illustrate the resulting scatter (Supplementary Note~10). We calculated the non-Gaussian parameter\cite{rahman1964}
$\alpha_2(t) = 3\langle\Delta r^4\rangle/(5\langle\Delta r^2\rangle^2) - 1$
over all Li ions and time origins. Its maximum on a lag grid spaced by 1~ps up
to 100~ps, 10~ps up to 1~ns, and 50~ps beyond defines \tstar. Tracer and
collective mean-squared-displacement slopes were fitted over one of four windows (500--5000, 1000--5000, 1500--5000, and
500--4000~ps). We selected the window whose tracer log--log slope had a median closest to unity (with a small penalty on late starts), and treated temperatures with a median slope outside 0.7--1.3 as non-diffusive. Supplementary Fig.~\ref{fig:msd} marks the selected windows. Unless stated otherwise, errors for single-trajectory results were obtained from 2,000 bootstrap draws of blocks of consecutive time origins.

\begin{table}
\caption{\textbf{Peak time, string statistics and transport coefficients at 300--800~K.}}
\label{tab:states}
\footnotesize
\begin{tabular*}{\textwidth}{@{\extracolsep{\fill}}llrrrrrr@{}}
\toprule
system & $T$ (K) & \tstar{} (ps) & \Lw{} & $f_{\mathrm{str}}$ (\%) & $D^*$ (cm$^2$\,s$^{-1}$) & $\sigma_{\mathrm{Li}}$ (S\,cm$^{-1}$) & $H_R$ \\
\midrule
\LPS & 300 & 2200 & 2.95 & 40.6 & \num{1.84e-09}\,\textsuperscript{\emph{b}} & \num{7.86e-05} & 2.55 \\
 & 400 & 1700 & 4.29 & 77.5 & \num{6.31e-09}\,\textsuperscript{\emph{b}} & \num{1.69e-04} & 3.05 \\
 & 500 & 330 & 4.43 & 81.1 & \num{3.60e-08} & \num{3.87e-04} & 6.07 \\
 & 600 & 92 & 3.67 & 73.5 & \num{1.65e-07} & \num{9.04e-03} & 1.00 \\
 & 700 & 29 & 3.23 & 65.1 & \num{6.79e-07} & \num{8.92e-02} & 0.36 \\
 & 800 & 14 & 2.90 & 54.8 & \num{1.92e-06} & \num{1.05e-01} & 0.75 \\
\addlinespace
\LLZO & 300 & 5000\textsuperscript{\emph{a}} & 3.31 & 36.1 & \num{3.53e-10}\,\textsuperscript{\emph{b}} & \num{2.87e-05} & 1.72 \\
 & 400 & 2100 & 4.15 & 83.6 & \num{2.26e-09}\,\textsuperscript{\emph{b}} & \num{8.35e-05} & 2.84 \\
 & 500 & 330 & 4.13 & 83.9 & \num{1.21e-08} & \num{2.87e-03} & 0.35 \\
 & 600 & 70 & 3.73 & 79.4 & \num{5.52e-08} & \num{6.04e-03} & 0.64 \\
 & 700 & 23 & 3.46 & 72.7 & \num{1.98e-07} & \num{1.06e-02} & 1.11 \\
 & 800 & 12 & 2.94 & 60.8 & \num{6.13e-07} & \num{8.47e-02} & 0.38 \\
\addlinespace
\LPSCl & 300 & 360 & 3.70 & 81.5 & \num{1.71e-08} & \num{2.22e-03} & 1.02 \\
 & 400 & 40 & 3.20 & 70.5 & \num{2.20e-07} & \num{2.37e-02} & 0.93 \\
 & 500 & 9 & 2.73 & 53.7 & \num{1.71e-06} & \num{3.11e-01} & 0.44 \\
 & 600 & 4 & 2.46 & 39.1 & \num{6.79e-06} & \num{2.63e-01} & 1.72 \\
 & 700 & 2 & 2.36 & 31.4 & \num{1.84e-05} & \num{1.55e+00} & 0.68 \\
 & 800 & 1\textsuperscript{\emph{a}} & 2.27 & 28.4 & \num{3.54e-05} & \num{5.66e+00} & 0.31 \\
\bottomrule
\end{tabular*}

\smallskip
\raggedright\scriptsize
\Lw, ion-weighted string length; $f_{\mathrm{str}}$, fraction of the 5\% most mobile \ce{Li+} that belong to strings; $\sigma_{\mathrm{Li}}$, collective conductivity with charge $e$ per \ce{Li+}; $H_R = \sigma_{\mathrm{NE}}/\sigma_{\mathrm{Li}}$. Values are from one 10~ns trajectory per state. \textsuperscript{\emph{a}}Maximum of $\alpha_2$ at the last (\LLZO, 300~K) or first (\LPSCl, 800~K) lag of the grid. \textsuperscript{\emph{b}}Tracer mean-squared displacement not diffusive in the fit window.
\end{table}

\begin{figure}
\centering
\includegraphics[width=\textwidth]{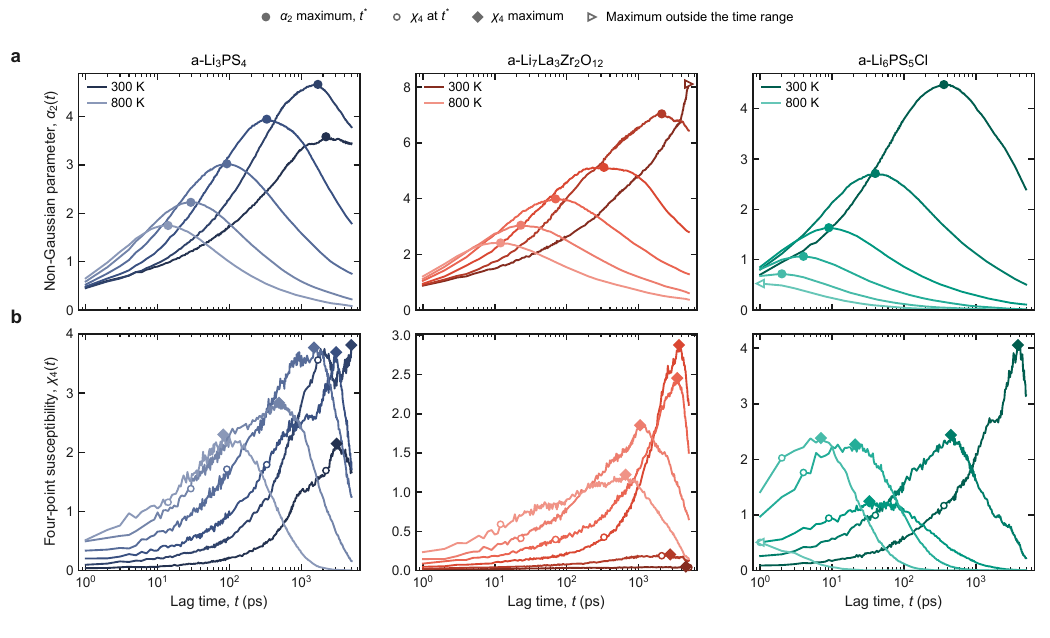}
\caption{\textbf{Li non-Gaussian parameter and four-point susceptibility at all temperatures in the three electrolytes.} \textbf{a}, Non-Gaussian parameter $\alpha_2(t)$ at 300--800~K (darker curves at lower
  temperature), with filled circles at the $\alpha_2$ maximum \tstar. \textbf{b}, Four-point susceptibility $\chi_4(t)$ of the Li self-overlap at $a=1.0$~\AA. Diamonds mark its maximum, open circles \tstar, and open triangles maxima lying outside the time range shown.}
\label{fig:heterogeneity}
\end{figure}

Supplementary Fig.~\ref{fig:heterogeneity} compares the non-Gaussian parameter
$\alpha_2(t)$ with the four-point susceptibility\cite{lacevic2003}
$\chi_4(t)=N[\langle Q^2\rangle-\langle Q\rangle^2]$ of the Li self-overlap
$Q(t)=N^{-1}\sum_i\Theta(a-|\Delta\mathbf{r}_i(t)|)$ at $a=1.0$~\AA.
Their peaks generally occur at different lags. The first locates the strongest
deviation from a Gaussian displacement distribution, and the second the largest
fluctuations in the fraction of Li ions remaining near their initial positions. In \LLZO{} at
300~K and \LPSCl{} at 800~K, the largest sampled $\alpha_2$ falls at the last
and first grid point, respectively.

\section{Replacement strings and capture timing}\label{sec:strings}

In supercooled liquids, mobile particles occupy one another's previous positions,
forming strings.\cite{donati1998} The variation in string length upon cooling has
subsequently been related to the increase in the structural relaxation time of
glass-forming liquids.\cite{starr2013} Stringlike motion has also been
observed in crystalline \ce{Li10GeP2S12} and fluorite
conductors,\cite{xu2012,annamareddy2017} and strings and rings in disordered solids
have been associated with the propagation of local density
perturbations.\cite{hussein2025} We observe strings in all three electrolytes over the
entire temperature range investigated. Short strings predominate, with the fraction of
strings containing at least $L$ ions decreasing rapidly with $L$ (Extended Data
Fig.~2a). Since a string is identified from only two configurations, two ions can form
part of the same string irrespective of how far either ion subsequently moves back. To
assess the contribution of such replacements to single-ion motion, we therefore need to
follow the ions beyond the time interval used to identify the string (Supplementary
Notes~\ref{sec:host} and \ref{sec:relay}).

\textbf{String construction.} At up to 200 evenly spaced time origins $t_0$, we
selected the $\mathrm{round}(0.05N_{\mathrm{Li}})$ Li ions with the largest
displacements over $[t_0,t_0+\tstar]$. Selected ions $i$ and $j$ were linked under
minimum-image wrapped coordinates when
$\min(|\mathbf{r}_i(t_0+\tstar)-\mathbf{r}_j(t_0)|,$
$|\mathbf{r}_j(t_0+\tstar)-\mathbf{r}_i(t_0)|)<\delta$, where $\delta =
0.6\,r_{\mathrm{nn}}$ and $r_{\mathrm{nn}}$ is the median nearest Li--Li distance. The value of $\delta$ is 1.95--1.97~\AA{} in \LPS, 1.48--1.50~\AA{} in \LLZO, and
1.76--1.79~\AA{} in \LPSCl. Connected components of at least two ions define
replacement strings. In the isoconfigurational runs, we identified the strings from the unaveraged Li positions at
the ends of consecutive intervals starting at $t=0$, with $\delta$ computed once per starting configuration. In the capture-timing analysis, a directed replacement runs from ion $j$ to ion $i$ whenever the
final position of ion $j$ lies within $\delta$ of the starting site of ion $i$. The strings are the
groups of ions connected by these replacements, irrespective of their direction.

\begin{figure}
\centering
\includegraphics[width=\textwidth]{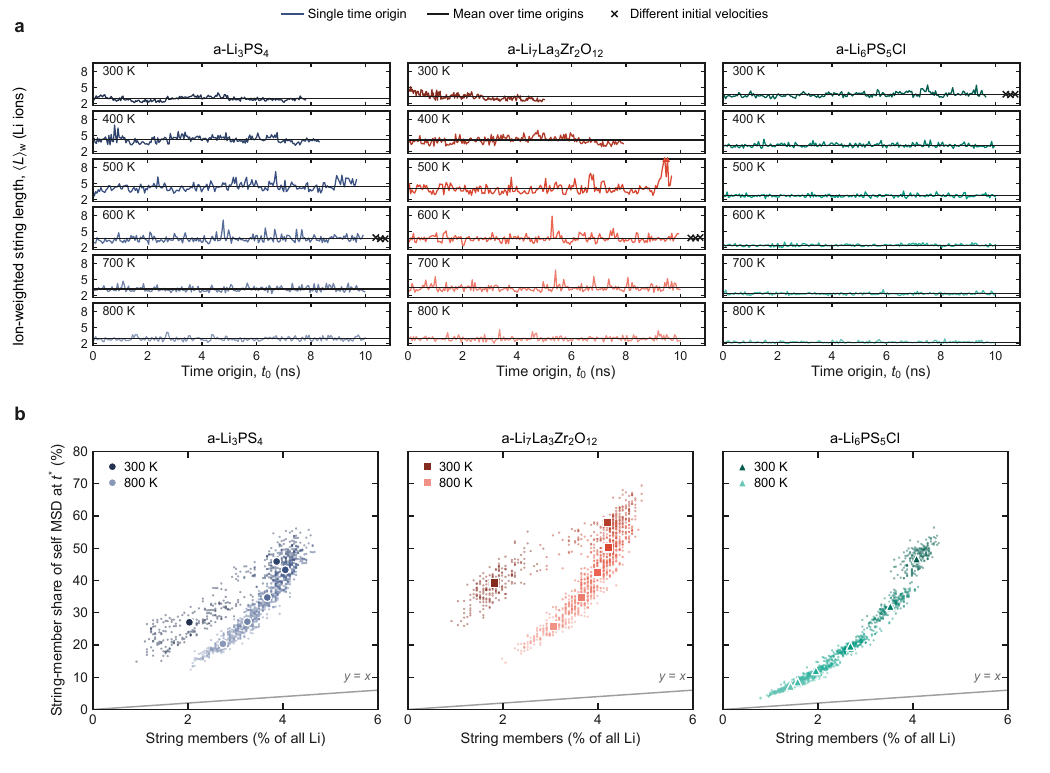}
\caption{\textbf{String length and self-displacement share across time origins.} \textbf{a}, Ion-weighted string length $\Lw=\sum L^2/\sum L$ over $[t_0,t_0+\tstar]$ at 200 time origins, one strip per temperature (300~K at top). Black lines give the mean over time origins and crosses runs with different initial velocities (\LPS{} and \LLZO{} at 600~K, \LPSCl{} at 300~K). \textbf{b}, Share of Li self mean-squared displacement at \tstar{}
  carried by string members against their fraction of all Li. Dots show single origins and large symbols the means at each temperature (darker at lower temperature), and the grey diagonal marks equal shares.}
\label{fig:strings-origins}
\end{figure}

The longest strings occur at isolated time origins
(Supplementary Fig.~\ref{fig:strings-origins}a). Combining the strings from all time origins gives the ion-weighted mean at that temperature. In panel b, individual origins as well as the means at each temperature lie above the line of equal shares. Ions in strings account for a larger share of self displacement than of the Li population. They contribute one-fifth to two-fifths of the Li self mean-squared displacement (MSD) (Extended Data Fig.~2b). This contribution is large in part because strings are selected from the ions with the largest displacements. The overlapping
windows show how this share varies along a trajectory.

\begin{figure}
\centering
\includegraphics[width=\textwidth]{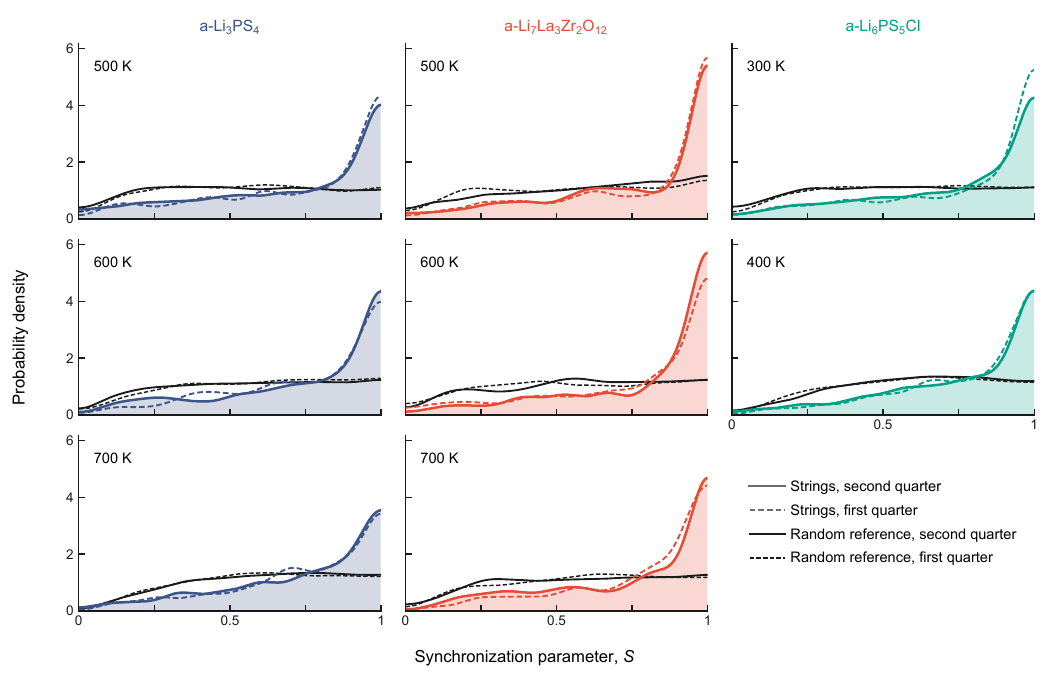}
\caption{\textbf{Capture synchronization within replacement strings.} Each panel shows the probability density of $S=1-(\max t_{\mathrm{c}}-\min t_{\mathrm{c}})$ for one electrolyte and temperature, with $t_{\mathrm{c}}$ in units of \tstar{}. Columns correspond to
  electrolytes, and rows correspond to temperatures. Coloured curves show replacements
  within the same string, and black curves show the random reference, obtained by
  drawing the same number of capture times from the other strings at the same time
  origin. Dashed and solid lines represent the first and second quarters of the
  trajectory, respectively, with the strings of the second quarter also shaded.}
\label{fig:temporal}
\end{figure}

\textbf{Capture synchronization.} The cooperative character of the replacements can be
examined through the intermediate positions of the Li ions. For each replacement in a string, we determine the time at which the incoming ion
last enters its neighbour's initial site during \tstar{}. If these times coincide, the
synchronization parameter $S$ is unity. The larger the time difference between the first
and last of these entries, the smaller the value of $S$. As seen in Extended Data
Fig.~2c, the probability density increases markedly near $S=1$ for ions within the same
string. The peak is largely absent when we draw the same number of entry times from
different strings starting at the same time origin. The tendency of replacements to
cluster in time is observed in both the early and later parts of the trajectories
(Supplementary Fig.~\ref{fig:temporal}) and in simulations with different initial
velocities.

The capture time of a replacement is the final entry of the incoming ion within $\delta$ of the site before the end of the interval, where the ion is counted as leaving the site only when it moves beyond $1.25\,\delta$. For a string $e$ with at least
two replacements and capture times $t_{\mathrm{c}}$ in units of \tstar{}, the synchronization $S_e$ and
its excess $D_e$ over a random reference are
\begin{equation}
S_e = 1 - \left(\max t_{\mathrm{c}} - \min t_{\mathrm{c}}\right), \qquad D_e = S_e - N_e
\end{equation}
where $N_e$ is the mean synchronization of 500 sets of the same number of capture times, taken
without replacement from the other strings at that time origin.
The estimate at each temperature is the mean of $D_e$ across time origins.
Supplementary Fig.~\ref{fig:temporal} shows the probability densities of $S$ in \LPS{} and \LLZO{}
at 500--700~K and in \LPSCl{} at 300 and 400~K, for replacements within the same
string and for the random reference, each from the first and second quarters of the trajectory.
These curves, like those in
Extended Data Fig.~2c, are obtained by smoothing the $S$ values of the strings and of the
random reference using a Gaussian kernel of bandwidth 0.05 with reflection
at 0 and 1.
The first and second quarters of each trajectory were analysed separately, with \tstar{}, the
mobile ions, and the cutoffs taken from the full trajectories. The excess is positive for all
electrolytes and temperatures shown, with means of 0.121--0.180 in the first quarter and
0.111--0.198 in the second. The runs with different initial velocities give excesses of
0.129--0.188. After matching endpoint geometry and a coarse measure of local mobility in the second
half of each trajectory, the residual excess is 0.075--0.137, except in \LLZO{} at 600~K, where it is $0.056 \pm 0.080$.

\textbf{Event-centred model.} Each replacement contributed the interval of its final capture
and three earlier intervals of the same replacement as controls. The baseline classifier used the distance of the
incoming ion from the site and its approach over the preceding 5~ps. The full model added
three variables, each evaluated before the predicted interval. They are whether the original
ion had left the site, the fraction of the other replacements of the string whose incoming ion was already
within its site, and the smallest distance of the framework atoms from the straight line joining the
starting position of the incoming ion to the site.
At time origins not used in the fit, the gain in log conditional probability, averaged with equal weight over temperatures, was $0.140 \pm 0.025$ nats per replacement in \LPS{} across 500--700~K, $0.134 \pm 0.076$ in \LLZO{} across 500--700~K, and $0.103 \pm 0.017$ in \LPSCl{} at 300 and 400~K. The most informative variable was the fraction of
other replacements in the string that had already occurred. 

Captures along a string follow no common order across electrolytes and temperatures. A signed score of the capture order is positive in \LLZO{} at 500~K, negative in \LPS{} at 600~K and \LPSCl{} at 400~K, and indistinguishable from zero in the remaining cases.
In supercooled liquids, different segments of a long string have similarly been found to
move at different times, with particles within a segment moving
together.\cite{gebremichael2004} Intermittent motion along a string has also been
discussed in terms of propagating density perturbations in disordered
solids.\cite{hussein2025}

\section{Framework relaxation and Li back-correlation}\label{sec:host}

To determine how much of the displacement of a Li ion during \tstar{} is retained,
we follow its motion over a second time interval of the same duration. For two
consecutive intervals of duration $\Delta t$, we denote the displacement vectors of
the ion by $\mathbf a$ and $\mathbf b$ and calculate their correlation as $C(\Delta
t)=\sum\mathbf a\cdot\mathbf b/\sum|\mathbf a|^2$. For stationary motion, the MSD
over the two intervals is then $\langle|\mathbf a+\mathbf b|^2\rangle =
2\langle|\mathbf a|^2\rangle(1+C)$. Accordingly, doubling the observation time
leaves the MSD unchanged for $C=-1/2$ and doubles it for $C=0$.

Extended Data Fig.~1a shows the variation of $C$ with $\Delta t$ normalized by
\tstar{} (Supplementary Table~\ref{tab:states}) for each glass and temperature. At the shortest
intervals examined, $C$ is close to $-1/2$, as expected for ions vibrating around their equilibrium
positions. With increasing $\Delta t$, it gradually approaches zero. At $\Delta
t=\tstar{}$, we still observe an appreciable negative correlation. The correlation
remains negative even for the most mobile Li ions selected on the basis of their
displacement during the first interval (open diamonds in Extended Data Fig.~1a). On
average, these mobile ions retrace a small fraction of their initial displacement along
the hopping direction, up to about one-fifth. In lithium metasilicate, Heuer et
al.\cite{heuer2002} followed Li ions displaced by one nearest-neighbour distance. With
the second interval held fixed at each temperature, the mean backward component of the
displacement decreased as the first interval was lengthened. In a separate study of
lithium metasilicate, Habasaki et al.\cite{habasaki2002} observed subdiffusive growth of
the Li MSD near the maximum of the non-Gaussian parameter.

In a crystal, immediately after an atom exchanges positions with a vacancy, the vacancy
is still one of its nearest neighbours. Consequently, the atom has a higher probability
of jumping back than of jumping to any one of the other neighbouring sites. In a
face-centred cubic lattice, for example, this correlation between successive jumps
reduces the tracer diffusion coefficient by about 20\% relative to that for an
uncorrelated random walk.\cite{compaan1956,murch1989}

In thiophosphate glasses\cite{hayashi2001,tatsumisago2013,stoffler2019} and amorphous
Li--La--Zr--O films,\cite{kalita2012} lithium ions migrate through a disordered structure
in which the local environment varies from site to site. In a glass, the sites available
for Li migration are not defined by a lattice as they are in a crystal. In their
simulations of lithium silicate glasses, Lammert et
al.\cite{lammert2003} found that the number of sites only slightly exceeded the number of
Li ions. The observation that alkali ions preferentially jump into empty sites has
motivated a description of ion transport in alkali silicate glasses in terms of mobile
vacancies.\cite{cormack2002,lammert2010} Cooperative jumps of the more mobile Li ions
have also been reported in lithium metasilicate glass.\cite{habasaki1999} In the present
work, we use the position of each Li ion before it hops to locate a site in the
disordered structure. We can thus follow the occupation of a site during the time in
which the Li ion tends to move back and the framework has yet to relax on the
nearest-neighbour length scale (Extended Data Fig.~1). This approach requires no prior
knowledge of the distribution of vacant sites in the glass.

\begin{figure}
\centering
\includegraphics[width=\textwidth]{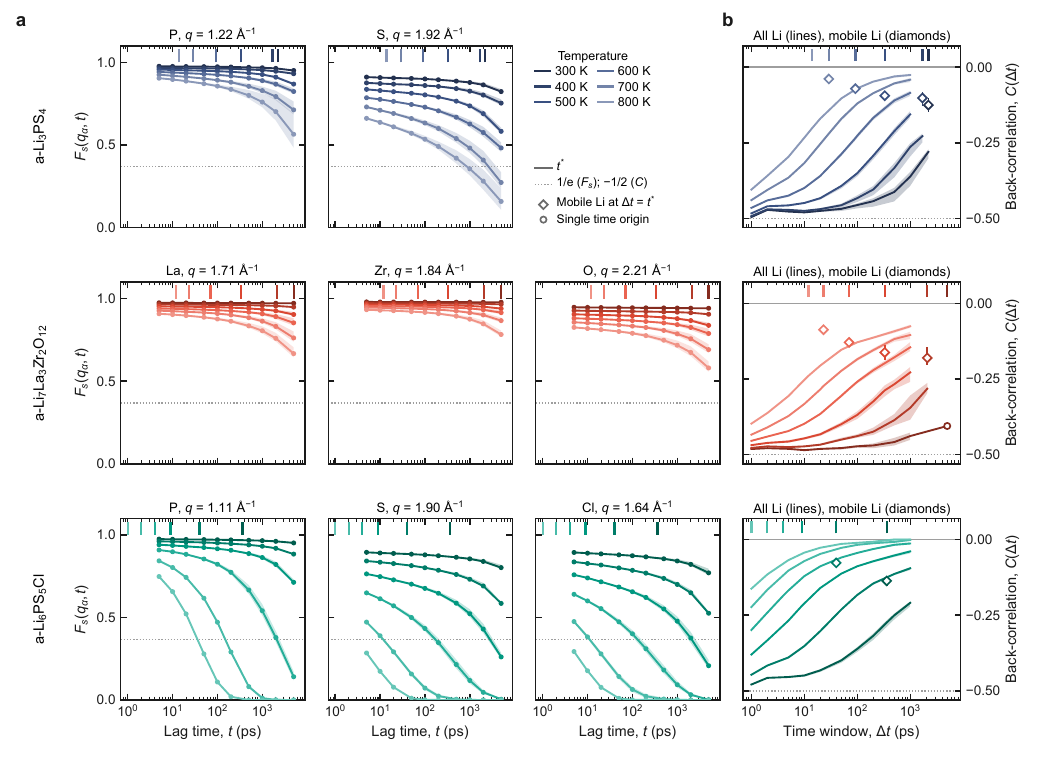}
\caption{\textbf{Framework relaxation and Li back-correlation in absolute time.} \textbf{a}, $F_s(q_\alpha,t)$ of each framework species at 300--800~K (darker curves at lower temperature). Dotted lines mark $1/e$ and top ticks \tstar. \textbf{b}, $C(\Delta t)$ for all Li (lines) and the mobile Li at $\Delta t=\tstar$ (diamonds). Dotted lines mark the $-1/2$ limit of a bounded ion and top ticks \tstar. Error bars and shading are defined in Methods. The open circle (\LLZO{} at 300~K) rests on a single time origin.}
\label{fig:relaxation}
\end{figure}

In inorganic solid electrolytes for all-solid-state batteries, lithium ions can diffuse
over long distances while the atoms constituting the host structure remain relatively
immobile.\cite{janek2016,famprikis2019} For the present glasses, we calculated the self-intermediate
scattering function of each of the framework species at a wavevector corresponding to its
nearest-neighbour distance. As shown in Extended Data Fig.~1b and Supplementary
Fig.~\ref{fig:relaxation}, none of these functions has decayed to $1/e$ by \tstar{} at
any temperature in the three electrolytes. In simulations of lithium metasilicate below
the glass transition, Li ions jumped between neighbouring sites while the silicate
network underwent small local fluctuations.\cite{heuer2002network} Local network motion
can affect ion mobility even when the site positions change little.\cite{heuer2004} Our
measure of translational relaxation does not exclude local reorientations such as those
of the \ce{PS4^{3-}} anions reported by Smith and Siegel\cite{smith2020} in glassy
\ce{Li3PS4}.

We evaluated $F_s$ of each framework species at $q_\alpha = 2\pi/r_\alpha$, where
$r_\alpha$ is the median nearest same-species distance, at lags of 5 to
5000~ps from time origins spaced every 50~ps. The relaxation time $\tau_\alpha$ is
the lag at which $F_s = 1/e$, obtained by log-linear interpolation. Where $F_s$ remains above $1/e$ at 5~ns,
$\tau_\alpha$ exceeds 5~ns, which is the case for all framework species in \LLZO{} at the sampled temperatures, in \LPS{} at 600~K, and in \LPSCl{} at 300~K.
The correlation between successive Li displacements was computed at lags of 1 to 1000~ps, and at \tstar{}
whenever $2\tstar\leq10$~ns, from time origins spaced every 10~ps. Supplementary
Fig.~\ref{fig:relaxation} shows both quantities on the same time axis. The correlation is negative
over a wide range of interval lengths while the translational relaxation of the framework remains slow.

\section{Site refilling and Li return}\label{sec:relay}

In \LLZO{}, about a quarter of the mobile Li ions
are found within a distance $\delta$ of their initial positions at $2\tstar$ if their
sites are vacant at \tstar{}, compared with only about one-eighth if the sites are
refilled. The probability of return is similarly reduced by about half in \LPS{} and
\LPSCl{} (Supplementary Table~\ref{tab:relay-glasses}).

We project the ion's displacement during the second interval onto the direction of its
first hop and divide the projection by the length of that hop. A normalized projection of
$u=-1$ thus corresponds to a reversal of the axial displacement. The ion can still be
some distance from its initial position owing to motion perpendicular to the hopping
direction. After accounting for the length of the first hop and for whether the ion lands on another ion's
initial site, the coefficient
$\beta$ (equation (1) of the article) is the difference between the mean value of $u$ for
the same ion when its site is refilled and that when the site remains vacant. For each electrolyte, $\beta$ is positive in both independently prepared glasses and amounts on average to 5--9\% of the first hop length (Supplementary Table~\ref{tab:relay-glasses}).

Each point in Supplementary Fig.~\ref{fig:relay-detail}a represents one ion in \LPS{}. Its
horizontal coordinate is the mean of $u$ over runs in which the starting site
remains vacant, and its vertical coordinate is the mean over runs in which the
starting site is refilled. The plot includes only ions for which both occupancy
states occur in runs from the same starting configuration (171--222
per configuration, 2,029 in total). Of these, 15 ions lie outside the range shown.
Because an ion is included only in runs in which it is among the 5\% most mobile Li
ions, each mean is based on few runs (per ion, a median of 1 run with the starting
site vacant and 3 runs with the starting site refilled), and the means with the
starting site vacant are therefore more scattered.
The within-ion differences between these two means take both positive and negative
values (Supplementary Fig.~\ref{fig:relay-detail}b, one curve per starting configuration, with
a Gaussian kernel bandwidth of 0.10). In panel b, 10 differences lie outside the
range shown. These differences are not corrected for the
length of the first hop and the landing site, so their means (0.03--0.12 across
configurations) differ from $\beta$. After this correction, $\beta$ is positive in all ten starting configurations (0.009--0.105). The
histograms in panel c pool all ions and configurations.
For the maps of Fig.~1e--g, the plane of projection contains the first-hop direction of the ion and a
perpendicular axis obtained from a random vector drawn for each run. The folded projections were binned at
0.1~\AA{} and smoothed with a Gaussian of standard deviation 0.25~\AA, with equal weights for
starting configurations and glasses. The curves of Extended Data Fig.~1c are Gaussian kernel density estimates of $u$ with
bandwidth 0.06. Fig.~2b shows other Li and framework atoms within
3~\AA{} on either side of the projection plane. Fig.~1b--d show
other atoms within 1.5~\AA{} of the projection plane at $t=0$. Extended Data Fig.~3b shows other Li atoms within 2.5~\AA{} of the projection plane at the
initial time, with the trajectory projected onto the plane of largest
positional spread.

\begin{figure}
\centering
\includegraphics[width=\textwidth]{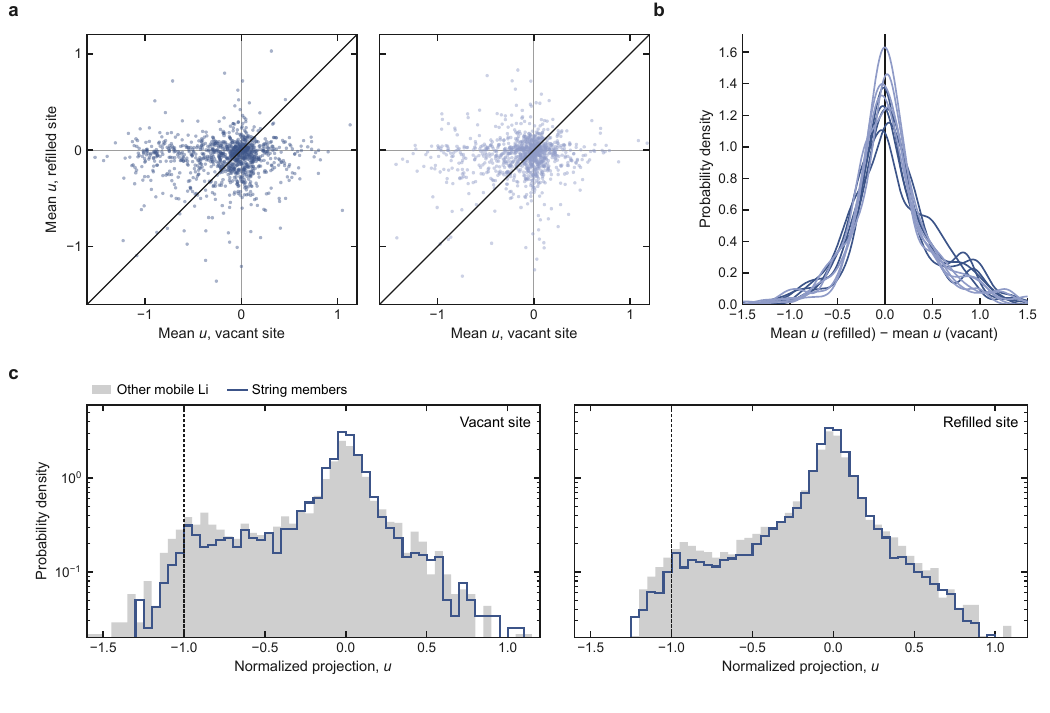}
\caption{\textbf{Backward motion of the same ion from vacant and refilled sites in \LPS{} at 600~K.} \textbf{a}, Each point represents one ion. The mean normalized projection $u=\mathbf{a}\cdot\mathbf{b}/|\mathbf{a}|^2$ over runs with a refilled starting site is plotted against the mean over runs with a vacant starting site (one panel for each of the two glasses). The diagonal line indicates equal means. \textbf{b}, Distributions of the within-ion difference between these two means, with one curve per starting configuration (colours as in \textbf{a}). \textbf{c}, Distributions of $u$ on a logarithmic scale for string members (blue) and other mobile Li (grey) with vacant (left) and refilled (right) starting sites. Dashed lines at $u=-1$ mark a backward displacement of one first-hop length.}
\label{fig:relay-detail}
\end{figure}

\textbf{Site occupancy and backward motion.} At 600~K in \LPS{} and \LLZO{} and at 300~K in \LPSCl{},
the two glasses provide 34,500, 30,400, and 45,000
observations of mobile \ce{Li+}, respectively. The regressions use only ions that are mobile in at
least two runs. At each temperature, every mobile \ce{Li+} started with no other \ce{Li+} within $\delta$, and 97.9--99.7\% of these ions left their sites by \tstar{}. At 91.5--93.1\% of the refilled sites, the
incoming ion stayed within $\delta$ for at least three consecutive frames among the five
unaveraged frames centred on \tstar{}. In the one \LPSCl{} glass studied at 400~K, this fraction was 89.8\%.

At these temperatures, $\beta$ is positive in all five starting
configurations of each glass (Supplementary Table~\ref{tab:relay-glasses}). Between the two glasses,
$\beta$ differs by $0.008 \pm 0.048$ in \LLZO{} and by $0.014 \pm 0.034$ in \LPSCl{}.

\textbf{Shifted second interval.} We shifted the second interval by 5~ps so that the
position averages of the two intervals shared no frames. We denote the resulting
coefficient by $\beta'$. The mean of the two glass estimates for $\beta'$ is $0.023 \pm 0.019$ in \LPS{},
$0.019 \pm 0.024$ in \LLZO{}, and $0.049 \pm 0.017$ in \LPSCl{}. For the individual glasses,
$\beta'$ is 0.015--0.053 and differs significantly from zero only in \LPSCl{}. For the \LPSCl{} glass
at 400~K, $\beta'$ is $0.006 \pm 0.021$.

\textbf{String membership.} The high ionic conductivities of crystalline
garnets,\cite{murugan2007} argyrodites,\cite{deiseroth2008} and
\ce{Li10GeP2S12}\cite{kamaya2011} have motivated numerous studies of the migration
pathways of lithium ions. For example, molecular dynamics (MD) simulations of lithium garnets have shown that
several neighbouring ions can participate in a concerted jump.\cite{jalem2013} Depending
on the occupancy of the sites along the migration pathway, the energy barrier for the
concerted migration of several lithium ions can be lower than that for the migration of
an individual ion.\cite{he2017} Stringlike motion has likewise been associated with fast
ion transport.\cite{xu2012,annamareddy2017,morgan2021} In both sulfide and oxide glasses,
we observe vacancy relays in which the departing and refilling ions belong to the same replacement string.

As seen in Extended Data Fig.~1c, the peak near $u=-1$ is less pronounced for Li ions in
strings than for the remaining mobile Li ions. Supplementary Table~\ref{tab:relay-glasses} also gives the fraction
of refilled sites occupied by a member of the departing ion's string.
Among all mobile Li ions in \LLZO{} and \LPSCl, the string members
retraced less of their displacement than the mobile ions outside strings, with back-correlation differences of
$+0.070 \pm 0.014$ and $+0.076 \pm 0.011$, respectively. In \LLZO,
this difference was $+0.063 \pm 0.018$ for refilled
sites and $+0.050 \pm 0.024$ for vacant sites. In
\LPSCl, it was $+0.052 \pm 0.014$ for refilled sites
and $+0.082 \pm 0.017$ for vacant sites.
The two classifications are related, since a mobile ion that occupies another
mobile ion's starting site also links the two ions in a string when their
unaveraged positions satisfy the replacement criterion.

\textbf{Refilling for all departing ions.} The most mobile ions represent only part of
the Li ions that leave their sites. Repeating the comparison for every ion that leaves
its site yields the same result. When its site is refilled, the same ion retraces less of
its displacement and has a lower probability of return (Supplementary Table~\ref{tab:relay-glasses}). We also
fitted equation (1) of the article to all
\ce{Li+} that are farther than $\delta$ from their starting positions at \tstar{}
and to those among them that do not belong to the 5\% most mobile ions
(Supplementary Table~\ref{tab:relay-glasses}). The latter account for 55.5\% of all departing ions
in \LPS{}, 36.4\% in \LLZO{}, and 34.1\% in \LPSCl{}. They moved 2.7, 1.9, and
2.2~\AA{} on average during the first interval in \LPS{}, \LLZO{}, and \LPSCl{},
compared with 4.3, 2.9, and 3.4~\AA{} for the 5\% most mobile ions. For all
departing ions, $\beta$ is positive in all ten starting configurations of each
electrolyte. For departing ions outside the 5\% most mobile ions, $\beta$ is positive in every
starting configuration of \LPS{} and \LPSCl{} and in most starting configurations of
\LLZO{}. For the same ion, the return probability is lower in runs with a refilled
site than in runs with a vacant site by 24.8, 23.6, and 24.7 percentage points for
all departing ions in \LPS{}, \LLZO{}, and \LPSCl{}, respectively. For the 5\% most
mobile ions, the corresponding differences are 9.4, 22.0, and 16.3 percentage
points. The comparison of the same ion with and without refilling gives the same result
for the less mobile departing ions as for the 5\% most mobile. The suppression of return by refilling is thus not confined to
the ions selected for their large displacements. This comparison uses the first two intervals of each run.

\textbf{Direction of the refilling ion.} We used the averaged positions at \tstar{}
and the displacements of both ions over the first interval. A refill is classified
as an exchange of sites between the two ions if the departing ion lies within
$\delta$ of the starting position of the refilling ion at \tstar{}. The remaining refills are classified as same-direction or opposite-direction according to whether
the scalar product of the two displacements is positive or negative. For the 5\%
most mobile ions, same-direction, opposite-direction, and exchange refills account
for 62\%, 34\%, and 4\% of refilled sites in \LPS{}, 61\%, 31\%, and 8\% in \LLZO{},
and 45\%, 46\%, and 8\% in \LPSCl{}. For all departing ions, the corresponding
shares are 65\%, 31\%, and 4\% in \LPS{}, 64\%, 29\%, and 7\% in \LLZO{}, and 48\%,
44\%, and 7\% in \LPSCl{}. For the 5\% most mobile ions, the mean cosine of the
angle between the two displacements is 0.15, 0.12, and $-0.07$ in \LPS{}, \LLZO{},
and \LPSCl{}, respectively.

\textbf{Runs with refilling blocked.} The repulsive potential is $U(d) = K(R-d)^3/3$ for $d<R$, where $d$ is the distance from the site centre, $R = \delta + 0.3$~\AA{}, and $K$ is set by $U(\delta) = 10\,k_{\mathrm{B}}T$. For each starting configuration, we used half of the isoconfigurational runs to select 45--100 sites at least 8~\AA{} apart and the other half for comparison. With repulsion, we performed one run per starting configuration for \LPS{} and \LPSCl{} and three for \LLZO{}, where fewer ions leave their sites. In these runs, none of the selected sites is refilled at \tstar{}. In \LPS{}, \LLZO{}, and \LPSCl{}, $10.7 \pm 2.0$\%, $8.7 \pm 2.7$\%, and $10.0 \pm 2.1$\% of all ions starting at these sites are away from them at $2\tstar$, compared with $29.4 \pm 1.1$\%, $26.5 \pm 1.7$\%, and $29.5 \pm 1.6$\% without repulsion, respectively. The errors and the shading in Fig.~1h--j were obtained by omitting one of the ten starting configurations of each electrolyte at a time.

\begin{table}
\caption{\textbf{Return probability and occupancy coefficient in the isoconfigurational ensembles.}}
\label{tab:relay-glasses}
\footnotesize
\begin{tabular*}{\textwidth}{@{\extracolsep{\fill}}lccccc@{}}
\toprule
 & \multicolumn{2}{c}{return (\%)} & same-ion difference & & same-string \\
\cmidrule{2-3}
ions & vacant & refilled & (percentage points) & $\beta$ & refills (\%) \\
\midrule
\multicolumn{6}{@{}l}{\LPS, 600~K} \\
\quad 5\% most mobile, one glass & 16.3 & 6.6 & $-12.4 \pm 3.0$ & $0.055 \pm 0.029$ & 64 \\
\quad 5\% most mobile, the other glass & 9.6 & 4.7 & $-6.5 \pm 2.5$ & $0.042 \pm 0.026$ & 51 \\
\quad 5\% most mobile\textsuperscript{\emph{a}} & 13.0 & 5.7 & $-9.4 \pm 2.0$ & $0.049 \pm 0.020$ &  \\
\quad all departing ions\textsuperscript{\emph{a}} & 27.4 & 11.0 & $-24.8 \pm 1.4$ & $0.068 \pm 0.013$ &  \\
\quad departing ions, not in the 5\%\textsuperscript{\emph{a}} & 32.0 & 17.6 & $-21.2 \pm 2.1$ & $0.068 \pm 0.022$ &  \\
\addlinespace
\multicolumn{6}{@{}l}{\LLZO, 600~K} \\
\quad 5\% most mobile, one glass & 24.6 & 11.5 & $-23.0 \pm 3.6$ & $0.073 \pm 0.037$ & 73 \\
\quad 5\% most mobile, the other glass & 25.0 & 11.7 & $-21.0 \pm 4.2$ & $0.081 \pm 0.031$ & 73 \\
\quad 5\% most mobile\textsuperscript{\emph{a}} & 24.8 & 11.6 & $-22.0 \pm 2.8$ & $0.077 \pm 0.024$ &  \\
\quad all departing ions\textsuperscript{\emph{a}} & 30.8 & 15.7 & $-23.6 \pm 2.1$ & $0.083 \pm 0.019$ &  \\
\quad departing ions, not in the 5\%\textsuperscript{\emph{a}} & 38.3 & 26.7 & $-16.0 \pm 3.7$ & $0.073 \pm 0.045$ &  \\
\addlinespace
\multicolumn{6}{@{}l}{\LPSCl, 300~K} \\
\quad 5\% most mobile, one glass & 24.3 & 9.8 & $-19.4 \pm 2.8$ & $0.070 \pm 0.024$ & 82 \\
\quad 5\% most mobile, the other glass & 17.4 & 8.8 & $-13.1 \pm 2.6$ & $0.084 \pm 0.024$ & 75 \\
\quad 5\% most mobile\textsuperscript{\emph{a}} & 20.8 & 9.3 & $-16.3 \pm 1.9$ & $0.077 \pm 0.017$ &  \\
\quad all departing ions\textsuperscript{\emph{a}} & 28.6 & 12.5 & $-24.7 \pm 1.8$ & $0.086 \pm 0.013$ &  \\
\quad departing ions, not in the 5\%\textsuperscript{\emph{a}} & 36.7 & 25.0 & $-18.4 \pm 4.0$ & $0.078 \pm 0.046$ &  \\
\addlinespace
\multicolumn{6}{@{}l}{\LPSCl, 400~K} \\
\quad 5\% most mobile & 13.6 & 6.5 & $-10.8 \pm 2.5$ & $0.037 \pm 0.024$ &  \\
\bottomrule
\end{tabular*}

\smallskip
\raggedright\scriptsize
Return, probability of lying within $\delta$ of the starting site after two intervals. Same-ion difference, return probability in runs with a refilled site minus that in runs with a vacant site, averaged over ions for which both kinds of runs occur. Each ion counts once here, whereas the return columns count every departure. $\beta$, coefficient of site occupancy in equation (1) of the article. Same-string refills, share of refilled sites whose refilling ion belongs to the departing ion's string. All departing ions, all ions farther than $\delta$ from their starting positions at \tstar{}. Errors ($\pm$) are defined in Methods. \textsuperscript{\emph{a}}Mean of the two glass estimates.
\end{table}

\section{Occupancy coefficient across temperature}\label{sec:relaytemp}

\begin{figure}
\centering
\includegraphics[width=3.33in]{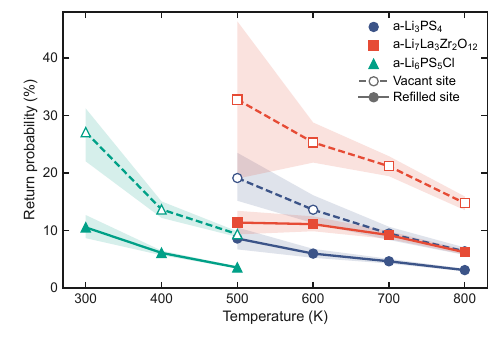}
\caption{\textbf{Return of mobile Li ions to vacant and refilled sites at different temperatures.} Probability that a mobile ion lies within $\delta$ of its initial position at $2\tstar$ in the 10~ns trajectories. Shading is defined in Methods.}
\label{fig:return-temperature}
\end{figure}

For each electrolyte, \tstar{} varies by more than an order of magnitude with temperature (Supplementary Table~\ref{tab:states}), and we adjust the duration of the two intervals
accordingly. The probability of return decreases with increasing temperature for both vacant and refilled sites (Supplementary Fig.~\ref{fig:return-temperature}).

On cooling, sites are increasingly refilled by ions from the same string (Supplementary Table~\ref{tab:relay-temperature}). At the lowest temperature, about three-quarters of the refilling ions belong to the same
string as the departing ion, compared with less than half at the highest temperature. The fraction of mobile Li ions involved in strings
also decreases with increasing temperature over the same range (Supplementary
Table~\ref{tab:states}). Refilling by a member of the same string is thus the predominant
form of the exchange at low temperatures, whereas on heating a site is refilled as often
by an ion outside the string. Making the comparison of Supplementary Note~\ref{sec:relay} for the same ion along a single
trajectory, we find that the ion likewise retraces less of its displacement when its site
is refilled, and this difference decreases on heating.

Return probabilities were compared along three types of trajectories: the 10~ns trajectories of one glass, the runs of the same glass with different initial velocities, and the 9~ns trajectories of the other glass. We fitted equation (1) of the article separately to each trajectory that contains at least 12 pairs of intervals and has a \tstar{} of at least five frames. A single trajectory contains fewer pairs of intervals than an isoconfigurational ensemble, so $\beta$ is less precise here. We therefore describe the temperature dependence using the return probabilities, which are lower for refilled sites in every trajectory. In \LLZO{} at 300~K,
$\tstar = 5000$~ps leaves no pair of intervals with averaged end positions within 10~ns, and in \LPSCl{} at
600--800~K, $\tstar = 1$--4~ps spans fewer than five frames. Three low-temperature
trajectories (\LPS{} at 300 and 400~K and \LLZO{} at 400~K) hold two pairs of intervals
each, too few to estimate $\beta$.
The return probability for a vacant site is 1.7--2.9 times that for a refilled site.
Supplementary Table~\ref{tab:relay-temperature} gives the results for the 10~ns trajectories. The three trajectories with different initial velocities and the 9~ns trajectory of the other glass give, in that order, $\beta$ values of 0.029, 0.045, 0.032, and $-0.002 \pm 0.036$ for \LPS{}
(600~K). The corresponding
values are 0.079, 0.076, 0.033, and $0.063 \pm 0.045$ for \LLZO{} (600~K), and 0.114, 0.043,
0.060, and $-0.045 \pm 0.070$ for \LPSCl{} (300~K). More than half of these estimates do not differ
significantly from zero.
Across the temperatures in Supplementary Table~\ref{tab:relay-temperature}, the refilling ion stayed
within $\delta$ for at least three consecutive frames around \tstar{} in 82.2--94.6\%
of refills. This percentage is lowest at the highest analysed temperature of each
electrolyte: \LPS{} at 800~K (84.1\%), \LLZO{} at 800~K (84.5\%), and \LPSCl{} at
500~K (82.2\%).

After shifting the second interval by 5~ps, the $\beta'$ values for \LPS{} at 500,
600, 700, and 800~K are 0.034, 0.023, 0.017, and 0.013, respectively. For \LLZO{} at
the same four temperatures, the values are 0.070, 0.028, $-0.009$, and 0.006. For \LPSCl{} at 300, 400, and 500~K, they are 0.081, 0.016, and 0.002. Of these, about half do not differ significantly from zero. We also repeated the regression with several other specifications at these temperatures. With raw positions instead of centred 5~ps means at the ends of the intervals, with the number
of mobile neighbours as a covariate, or with fixed effects for the time origins added to those for the
ions, $\beta$ stays positive at all of these temperatures. Replacing the ion effects by one effect per ion and starting site, the
single-trajectory analogue of a fixed starting configuration, also leaves $\beta$
positive at all of these temperatures, although most values are not significant. With overlapping pairs of intervals, in which the second interval of one pair is the first interval of the
next, $\beta$ is positive and significant except in \LLZO{}
at 500~K ($-0.015 \pm 0.067$). For the two 9~ns trajectories that give a non-positive $\beta$ (\LPS{} at 600~K and
\LPSCl{} at 300~K), ion $\times$ starting-site effects give $-0.065 \pm 0.209$ and
$-0.007 \pm 0.469$.

\begin{table}
\caption{\textbf{Occupancy coefficient along the 10~ns trajectories.}}
\label{tab:relay-temperature}
\footnotesize
\begin{tabular*}{\textwidth}{@{\extracolsep{\fill}}rrcc@{}}
\toprule
$T$ (K) & \tstar{} (ps) & $\beta$ & same-string refills (\%) \\
\midrule
\multicolumn{4}{@{}l}{\LPS} \\
500 & 330 & $0.058$ ($-0.040$ to $0.155$) & 74 \\
600 & 92 & $0.056$ ($0.020$ to $0.091$) & 60 \\
700 & 29 & $0.034$ ($0.018$ to $0.054$) & 49 \\
800 & 14 & $0.021$ ($0.010$ to $0.031$) & 38 \\
\addlinespace
\multicolumn{4}{@{}l}{\LLZO} \\
500 & 330 & $0.095$ ($0.022$ to $0.233$) & 79 \\
600 & 70 & $0.073$ ($0.028$ to $0.116$) & 70 \\
700 & 23 & $0.041$ ($0.018$ to $0.059$) & 61 \\
800 & 12 & $0.036$ ($0.021$ to $0.050$) & 44 \\
\addlinespace
\multicolumn{4}{@{}l}{\LPSCl} \\
300 & 360 & $0.108$ ($0.055$ to $0.184$) & 81 \\
400 & 40 & $0.043$ ($0.027$ to $0.059$) & 60 \\
500 & 9 & $0.019$ ($0.012$ to $0.025$) & 42 \\
\bottomrule
\end{tabular*}

\smallskip
\raggedright\scriptsize
Regression of equation (1) of the article along a single trajectory with time origins in place of different initial velocities; quantities are defined as in Supplementary Table~\ref{tab:relay-glasses}. Confidence intervals (Methods) are given in parentheses.
\end{table}

\section{Fixed-threshold isoconfigurational analyses}\label{sec:threshold}

A second analysis of the \LPS{} isoconfigurational ensembles uses a fixed
2.30~\AA{} displacement threshold rather than the top-5\% rule of the article. An ion is
persistently displaced (indicator $H$) when it lies more than 2.30~\AA{} from
its initial site at both 90 and 180~ps. It is a persistent string member
(indicator $Y$) when it belongs to an open replacement component over 0--90~ps
under the 2.30~\AA{} cutoff and remains more than 2.30~\AA{} from its initial
site at 180~ps.

Within each configuration, ion $i$'s string-participation propensity is the fraction of runs with $Y = 1$. The covariance between runs
$\hat Q = [M(M-1)N]^{-1}\sum_{s\neq t}\sum_i (Y_{si}-\bar Y_s)(Y_{ti}-\bar Y_t)$
estimates the true propensity variance free of the binomial noise of a finite number of runs.
In every starting configuration taken from the 10~ns trajectory, the propensity variance exceeds the
binomial noise by a factor of 4.5--5.1, $\hat Q$ is positive, and frequencies across
the other runs predict participation in the remaining run with an area under the receiver operating
characteristic curve of 0.80--0.81. Most persistently displaced ions are also persistent string members,
with $P(Y\mid H) = 74.6\%$, and a single
conversion rate per configuration leaves 5--12\% of $\hat Q$ unexplained.

\section{Refilling predicted from structure}\label{sec:refill}

In supercooled liquids, the dynamic propensity of particles has been linked to the
initial structure by running many simulations starting from the same
configuration.\cite{widmercooper2004,berthier2007} Here we use the same approach to
assess the extent to which a Li ion's participation in a string depends on the starting
configuration versus the initial velocities.
Extended Data Fig.~3a shows the spatial distribution of Li ions in \LPS{},
coloured according to their frequency of participation in strings in simulations
starting from the same configuration. We have selected the Li ion with the highest frequency of participation and
superimposed its trajectories across the runs in Extended Data Fig.~3b. Although
this ion belongs to a string in about one-third of the runs, in most runs it is not among the most mobile ions.
Even for this ion, the initial structure alone gives little indication of the path it will follow in an
individual run. Neighbouring Li ions tend to participate together in strings in the same run. In
\LPS{}, this occurs about three times as often as expected from their individual
propensities. Part of this correlation arises from the definition of a replacement,
which requires that both ions undergo large displacements.

Whether a site is readily refilled is also partly determined by the starting
configuration. We use the local environment of a Li ion to predict how frequently another
ion occupies its site once the original ion has left. Similar approaches based on local
structure have been used to identify particles susceptible to rearrangement in glassy
systems.\cite{cubuk2015,schoenholz2016} In previous work on \ce{Li3PS4}, the softness
calculated from the local environment of a Li ion was used to distinguish mobile from
immobile ions.\cite{chen2025} In analogy with the dynamic propensity of particles in
supercooled liquids,\cite{widmercooper2004,berthier2007} the predicted probability describes the
average behaviour over many trajectories. For each composition, we used the model fitted to one glass to rank the vacated sites in the other glass.

For each electrolyte, we used one glass to fit an L2-regularized logistic regression model for the refill indicator $O$ with binomial weights. We selected the regularization strength by
leave-one-configuration-out likelihood. The model uses 44 features in \LPS{} and 54 in \LLZO{} and
\LPSCl{}, all evaluated in the starting configuration. Six of them describe the neighbouring Li
ions, namely their numbers within 1.0, 1.5, and $2.0\,r_{\mathrm{nn}}$ of the site and the
distances to the three nearest. Four are the channel clearances defined in Supplementary
Note~\ref{sec:local}. The others are the Gaussian-weighted numbers of atoms of each element at
nine distances from 2 to 8~\AA{} (standard deviation 0.5~\AA), the distance to the nearest atom of
each element, the number and mean distance of the anions within 3.2~\AA, the number of Li ions
within 4.5~\AA, and the Voronoi volume.

The fraction of the configuration-dependent variance explained by a model is
$\mathrm{EV} = 1 - Q(O-\hat p)/Q(O)$, where $\hat p$ is the predicted refill probability and
\begin{equation*}
  Q(y) = \frac{\sum_i\sum_{s\neq t} y_{is}\,y_{it}}{\sum_i n_i(n_i-1)}
\end{equation*}
is the covariance between runs. Here $n_i\geq2$ is the number of runs in which site $i$ is
vacated, $s$ and $t$ run over these runs, and $y_{is}$ is centred by subtracting its mean over the vacated
sites of run $s$. In the other glass, the structure model accounts for $23.3 \pm 1.7$\%, $20.9 \pm 1.9$\%, and $25.3 \pm 1.6$\% of the variance in refilling associated
with the starting configuration in \LPS{}, \LLZO{}, and \LPSCl{}, respectively. The
model using only these six features accounts for $0.2 \pm 0.1$\%, $4.3 \pm 1.0$\%, and $7.2 \pm 0.8$\% in \LPS{}, \LLZO{}, and \LPSCl{}, respectively.
These values are means over the starting configurations of the other glass.
The curves in Extended Data Fig.~3c are Gaussian kernel regressions on the rank
percentile with a bandwidth of 7 percentile points, averaged over the five
starting configurations. Each site is weighted by the number of departures from it. In every starting configuration, the variance explained by the structure model was
significantly above zero.

The structural information relevant to refilling thus resides mainly in structural
features other than the number and distances of the Li neighbours. In a glassy
electrolyte, the local environment of a Li ion influences how readily it leaves its site.
Our results show that the same local environment also contains information on how readily
another Li ion occupies the site once it is vacated.

The predicted probability of refilling is a property of the site itself. For a given
starting configuration, this probability remains the same across runs, whereas the actual
occupancy of the site varies from run to run, so their effects can be separated. When a
site is actually refilled, the departing ion retraces less of its displacement,
consistent with the comparison for the same ion (Supplementary Note~\ref{sec:relay}).

For \LLZO{} and \LPSCl{}, we also compared the subsequent motion of ions leaving
sites with different predicted refill probabilities. We regressed $u$ for all
departing \ce{Li+} on the standardized predicted refill probability, the first-hop
length $|\mathbf{a}|$, and the landing-site indicator $J$, with a fixed effect for each run. The coefficient of the predicted probability is $0.0043 \pm 0.0063$
in \LLZO{} and $-0.0092 \pm 0.0053$ in \LPSCl{}.
Including the observed occupancy $O$ in the regression reduced this coefficient in every starting configuration, by $0.0079 \pm 0.0025$ in
\LLZO{} and $0.0100 \pm 0.0019$ in \LPSCl{}. The remaining coefficient is
$-0.0037 \pm 0.0066$ in \LLZO{} and $-0.0192 \pm 0.0057$ in
\LPSCl{}. It is negative in every starting configuration of \LPSCl{} and in most of those of \LLZO{}. When the return indicator $R$ replaces $u$, the coefficient of the
predicted probability is $-0.0136 \pm 0.0055$ in \LLZO{} and $-0.0067 \pm 0.0040$
in \LPSCl{}. For the 5\% most mobile \ce{Li+}, the
reductions in the coefficient for $u$ are 0.0092 in \LLZO{} and 0.0086 in \LPSCl{},
and the remaining coefficients are $-0.0030 \pm 0.0072$ and
$-0.0237 \pm 0.0060$, respectively.

In \LPSCl{}, before adjustment for occupancy, the coefficients of the
predicted refill probability were negative for both $u$ and the return
indicator $R$. Ions leaving sites with a higher predicted probability of
refilling thus retraced more of their displacement along the first hop but
returned to the site less often. Both coefficients describe differences between sites.

\section{Local Li environment and refilling}\label{sec:local}

The comparison in Extended Data Fig.~3c shows that the number and distances of the
neighbouring Li ions give little indication of whether a site will be refilled. However, the ion that
occupies the site is one of these neighbours. To determine where it originates, we identify
it in each run and locate its position in the starting configuration. This
analysis includes every Li ion that leaves its site, not only the most mobile ions.
Fig.~2c shows the site of the Li ion in Extended Data Fig.~3b. Each time this ion leaves,
another ion occupies the site at \tstar{}. The site has only two adjacent neighbours (defined below), and
they account for half of the refilling. The other half comes from a single non-adjacent
ion separated from the site by an S atom.

We examined the local Li environment in the first interval of each isoconfigurational
run (90~ps for \LPS{}, 70~ps for \LLZO{}, and 360~ps for \LPSCl{}). For both glasses of each composition, $N$ counts all Li
observations, $D$ counts departures and $O$ counts refills among those
departures. The original ion had to move farther than $0.6r$ and the
incoming ion had to finish closer than $0.6r$ to the original site, where
$r=r_{\mathrm{nn}}$. We used the five frames centred on \tstar{} to
average the final positions. Across 191,546 departures, the site was refilled in 133,660 cases, of which 130,350
involved a refilling ion that started within $2r$ of the vacated site.
Most vacated sites are thus occupied by another Li ion at \tstar{}, and the incoming ion
almost always starts within $2r_{\mathrm{nn}}$ of the site.

\subsection*{Initial positions of incoming ions}

We divided the initial Li neighbours of each site into the shells
$(0,r]$, $(r,1.5r]$ and $(1.5r,2r]$. For a pair within $2r$, we used
the midpoint of the shortest periodic segment joining the two positions.
The pair was adjacent if every other atom, including other Li ions, was
farther from this midpoint than half the length of the segment.
For each refill from within $2r$, the reference probability was the
fraction of Li ions adjacent to the site among all neighbours in the
shell containing the incoming ion. If all ions in a shell were equally likely to enter,
the probability of refilling from an adjacent position would equal the fraction of
adjacent positions in the shell. We averaged the observed adjacency
indicator and the reference probability over exactly the same refills
within each starting configuration, then averaged the starting configurations of each glass. Among refilling ions starting within $2r$ of the site, the fraction whose starting position is adjacent to the site is 49.9\% and 48.6\% in the two glasses of \LPS{}, 68.5\% and 69.7\% in \LLZO{}, and 64.7\% and 64.4\% in \LPSCl{}. The corresponding reference probabilities are 38.7\% and 37.9\% in \LPS{}, 58.9\% and 59.5\% in \LLZO{}, and 50.8\% and 50.7\% in \LPSCl{}. The differences are 11.2 and 10.7 percentage points in \LPS{}, 9.6 and 10.2 in \LLZO{}, and 13.9 and 13.7 in \LPSCl{}, with errors of at most 0.52 percentage points. The comparison concerns the two initial positions.

Figure~2e shows the motion between them for refills starting within $2r$. We superimposed the
refills after dividing all lengths by the initial distance between the starting position
and the site. The first coordinate is the position along the line joining them. The
second coordinate is the distance of the ion from this line, positive on the same side
as the reference atom and negative on the other side. The reference atom is the atom,
other than the two Li ions, initially closest to the midpoint of the line. In each
electrolyte, it is an anion (S in \LPS{}, O in \LLZO{}, and S or Cl in \LPSCl{}) in
at least 97\% of cases. We sampled the positions of the refilling ions up to \tstar{},
every 1~ps in \LPS{} and \LLZO{} and every 4~ps in \LPSCl{}. Each starting configuration
carried equal weight. To obtain the density, we divided the number of positions by the
corresponding annular volume. Before dividing, we smoothed both with a Gaussian of
standard deviation 0.03 times the distance between the starting position and the site.
At each point along the line, we divided the density by its maximum so that colour shows
the normalized transverse density profile. Near the left and right edges of each panel, few positions were
sampled, and the density is irregular. Lengths in the figure are plotted in units of
$r$, using the mean initial distance of the refills in each panel. Ions starting at
adjacent positions enter the site along nearly straight paths. At the midpoint, the
maximum of the density lies 0.2~\AA{} (\LPS{}), 0.1~\AA{} (\LLZO{}), and 0.4~\AA{}
(\LPSCl{}) from the line. Ions starting at other positions pass around the intervening
atom, and the corresponding distances are 0.5, 0.5, and 0.8~\AA{}. For both types of
starting position, the maximum lies on the side away from the reference atom.

An ion can enter the vacated site directly if no atom lies between them. An
ion separated from the site by a framework atom or by another Li ion must pass around the obstacle. Direct access is not required for refilling, however. A substantial fraction of the refilling ions start at non-adjacent positions, about half in \LPS{} and about one-third in \LLZO{} and \LPSCl{}. Ions refilling from adjacent positions also start closer to the site than
the others (Fig.~2d).

At the level of individual sites, a vacancy relay consists of a transfer between
neighbouring positions. The ion that occupies a vacated site is almost always one of its
nearest Li neighbours, and preferentially one that faces the site with no other atom in
between. The vacant position is thereby transferred to a neighbouring site about one
Li--Li spacing away. When the available sites only slightly outnumber the ions,\cite{lammert2003} a site vacated by one ion lies within one hop of several others. Ion transport in alkali silicate glasses has been described in terms of such
steps of mobile vacancies.\cite{cormack2002,lammert2010} A replacement string then
corresponds to a sequence of these transfers between neighbouring sites, although they
need not occur in order along the string (Extended Data Fig.~2c). In an open chain, the
transfers carry the vacant position from one end of the chain to the other, and the
members together displace the charge of one ion over this distance. In an
alkali silicate glass below the glass transition, the network motion is strongly
localized and causes no major fluctuations of the ionic sites.\cite{heuer2004} The
frameworks of the present glasses likewise retain their positional correlations over the
interval in which we follow the sites (Extended Data Fig.~1b). Local motion of the framework, such as
the reorientation of \ce{PS4^{3-}} anions reported for glassy \ce{Li3PS4},\cite{smith2020}
may open a path that was initially obstructed.

\subsection*{Refill probability and diversity of sources}

We fitted linear probability models for $O/D$ with the three shell counts,
the distances to the three nearest Li ions and four channel clearances.
The latter measure the minimum distance from a segment joining two
initial Li positions to an anion centre, capped at 4.5~\AA{}. We used
the values for the three nearest neighbours and the maximum among the
nearest six. Distances and clearances were divided by $r$. We then added
the number of adjacent Li ions within $2r$. These linear models use a
different baseline and error measure from the logistic models of
Supplementary Note~\ref{sec:refill}.

We fitted both models to one glass and subtracted the mean squared error of the extended model from that of the baseline in the other glass, without refitting. The differences in units of $10^{-6}$ were
$216 \pm 160$ for \LPS{}, $-64 \pm 110$ for \LLZO{}, and
$15 \pm 43$ for \LPSCl{}. The baseline error in \LPS{} was
0.204519. Fitting each \LPS{} glass separately gave a decrease of 2.36
and 1.99 percentage points in refill probability per additional adjacent
ion. Only in \LPS{} did the error reduction remain
significant after the activity and timing adjustments described below.

For each site refilled in $k\geq2$ runs, we counted the refills $n_j$
by each ion $j$. The probability that two different runs with refilling
had different sources was $1-\sum_j n_j(n_j-1)/[k(k-1)]$. We fitted the
same static models with one observation per eligible site, including
sites with only one source. Neither the adjacency coefficients in the individual glasses nor the error reductions in the three
electrolytes differed significantly from zero.

Once the number and distances of the neighbouring Li ions and the clearances of the
channels between them are known, the number of adjacent neighbours thus contributes almost
nothing to predicting whether a site will be refilled. Nor do sites with more adjacent
neighbours show a greater variety of refilling ions among the runs. The arrangement of the
neighbouring positions indicates which ion is likely to enter a site, but says little
about whether the site will be refilled. A single incoming ion is sufficient, and a site has on average two to three adjacent neighbours.

\subsection*{Local Li count and string membership}

The local Li density affects how the exchange takes place, however. Li ions with an additional
neighbour closer than $r_{\mathrm{nn}}$ leave their sites more often, as would be expected
from the strong Coulomb interaction between the cations.\cite{lammert2010} When such a
site is refilled, the departing and incoming ions belong less often to the same string. A
neighbour starting within $r_{\mathrm{nn}}$ moves only a short distance, and its
displacement need not be among the largest in the glass, so the ion is not included in a
string. When ions with smaller displacements are also linked into strings, this difference
largely disappears. The previously determined fraction of refills by a member of the same
string (Supplementary Note~\ref{sec:relay}) thus applies only to sites vacated by the most
mobile ions. At sites with close neighbours, a larger share of the refilling is
accomplished by ions that move a shorter distance.

For the adjusted models, we used all three
shell counts and the maximum clearance among the six nearest neighbours.
For each starting configuration, we estimated the frequencies of departure
and of departure with refill per run at the site, and the mean departure
frequency of other Li within $2r$ (zero if none). We used odd-numbered
runs to estimate these quantities for even-numbered runs and vice versa.
For outcomes conditional on departure or refill we also included the
fraction of the interval left after the first recorded displacement
of at least $0.6r$ from the site, set to zero if no exit was recorded.
This last variable uses information from the observation interval.

Keeping the same refilling ion, we constructed strings using the 5\% largest
displacements, displacements greater than $0.6r$, or all Li ions. We used unaveraged
endpoint positions for strings in all cases. In the adjusted model, each additional
Li ion within $r$ of the site increases the departure probability $D/N$ by
0.18--0.51 percentage points across the glasses. Among refills, each additional
neighbouring Li decreases the fraction in which the refilling ion and the departing
ion belong to the same string by 4.4--6.7 percentage points under the 5\% rule and
by 1.0--2.1 percentage points under the fixed displacement threshold. When all Li
ions are included, this change ranges from $-0.6$ to 0.6 percentage points and
varies in sign across glasses. The first three changes are significant
in every glass. Most of the difference between the ranked and unrestricted
results arises when the refilling ion alone or both ions fall outside the top 5\%.
Each configuration had equal weight in the fits.

\section{Collective displacement and ionic conductivity}\label{sec:dynamics}

Ionic conductivity depends on the collective displacement of all Li ions. We first examine
how well this quantity can be determined from a single trajectory.
When only the initial velocities are varied in three MD simulations of the same \LPSCl{}
glass at the same temperature, the largest and smallest values of the Li conductivity
differ by a factor of 8.6 (Extended Data Fig.~4a). These three trajectories,
however, yield nearly identical values of the average string length and the tracer
diffusion coefficient (Extended Data Fig.~4b).

In calculating the tracer diffusion coefficient, we sum the squared displacements of
the individual Li ions, $S=\sum_i|\Delta\mathbf r_i|^2$. For the conductivity, we
first add the displacement vectors of all Li ions, $\mathbf G=\sum_i\Delta\mathbf
r_i$, and then calculate $|\mathbf G|^2$. The slope of $\langle|\mathbf G|^2\rangle$
as a function of time gives the Li conductivity through the Einstein--Helfand
relation (equation (2) of the article).\cite{helfand1960,kubo1957}
Extended Data Fig.~4c shows the variation of $S$ and $|\mathbf G|^2$ with the
choice of time origin for a fixed interval \tstar{}. The fluctuations in $|\mathbf
G|^2$ are much larger than those in $S$ even though the displacements of the same Li
ions enter both sums. For each time origin we have only one resultant displacement
vector, much as in tracking the motion of a single particle.\cite{qian1991}

\begin{figure}
\centering
\includegraphics[width=\textwidth]{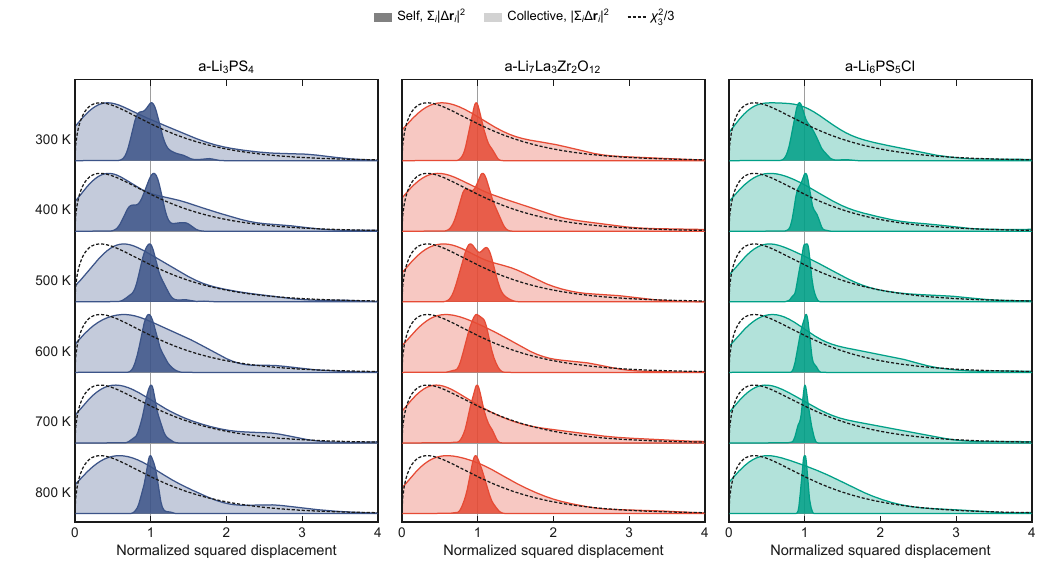}
\caption{\textbf{Distributions of self and collective squared Li displacements over time origins.} Kernel densities, scaled to unit peak height, of self $\sum_i|\Delta\mathbf{r}_i|^2$ (dark) and collective $|\sum_i\Delta\mathbf{r}_i|^2$ (light) squared Li displacement at \tstar{} over 200 time origins at each temperature, normalized by their means. Dashed curves give the $\chi^2_3/3$ density.}
\label{fig:precision-detail}
\end{figure}

If the three components of $\mathbf G$ are independent Gaussian variables of equal
variance and zero mean, the ratio of the standard deviation of $|\mathbf G|^2$ to its
mean is given by
\begin{equation}
  \frac{\sqrt{\mathrm{Var}\left(|\mathbf{G}|^2\right)}}{\left\langle|\mathbf{G}|^2\right\rangle} = \sqrt{2/3} \approx 0.82
  \label{eq:chi2}
\end{equation}
irrespective of the number of ions. The simulated ratio is close to this value at all
temperatures in the three electrolytes, whereas the corresponding ratio for $S$ is
much smaller (Supplementary Fig.~\ref{fig:precision-detail}). The precision of the tracer diffusion coefficient depends on
how many hops are sampled.\cite{he2018variance} For the collective conductivity, the
loss of averaging over individual ions makes convergence particularly
demanding.\cite{molinari2021}

\begin{figure}
\centering
\includegraphics[width=\textwidth]{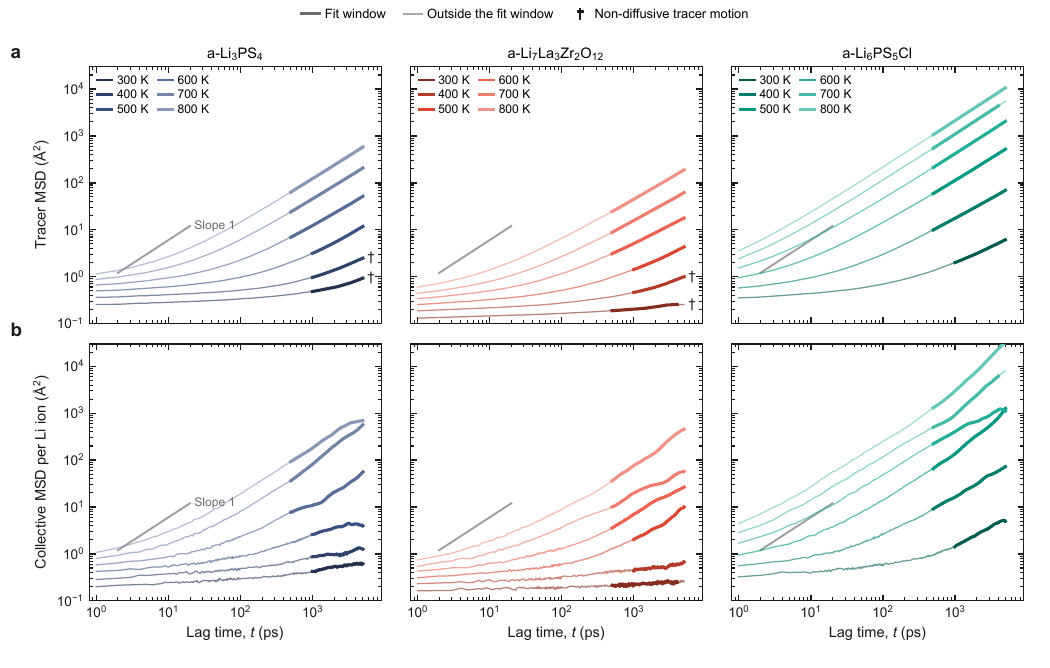}
\caption{\textbf{Tracer and collective Li mean-squared displacements across temperature.} \textbf{a}, Tracer
  mean-squared displacement at 300--800~K, with darker curves at lower temperature.
  \textbf{b}, Collective mean-squared displacement per Li, $\langle|\sum_i\Delta\mathbf{r}_i|^2\rangle/N_{\mathrm{Li}}$, at the same temperatures.
  Thick segments mark fit windows and grey segments unit log--log slope. A dagger $\dagger$ marks temperatures at which tracer motion is not diffusive (Supplementary Table~\ref{tab:states}).}
\label{fig:msd}
\end{figure}

\begin{figure}
\centering
\includegraphics[width=\textwidth]{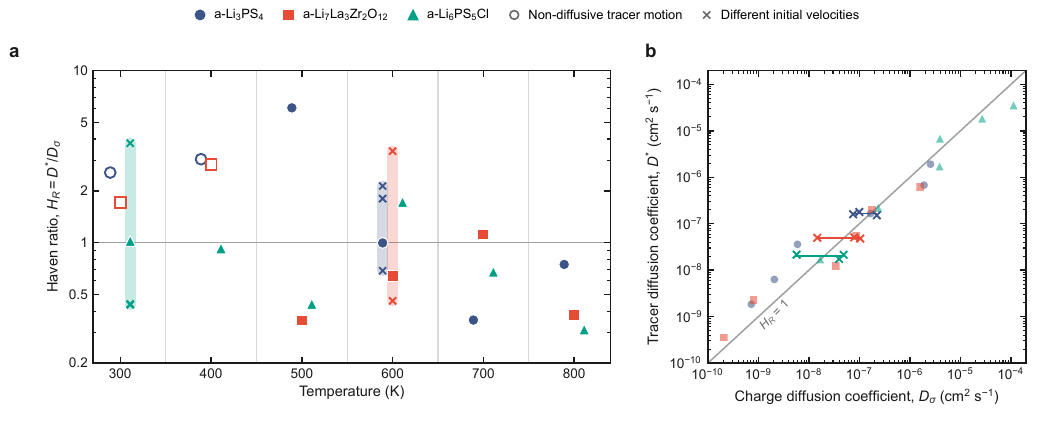}
\caption{\textbf{Single-trajectory Haven ratio.} \textbf{a}, Haven ratio $H_R=D^*/D_\sigma$ from a single
  10~ns trajectory, with the three electrolytes plotted side by side at each
  temperature. Shaded bars and crosses show three runs from the same glass differing
  only in initial velocities (\LPS{} and \LLZO{} at 600~K, \LPSCl{} at 300~K). Open
  symbols indicate where tracer motion is not diffusive. The grey horizontal line
  marks $H_R=1$. \textbf{b}, Tracer diffusion coefficient $D^*$ versus charge diffusion
  coefficient $D_\sigma$ for the 10~ns trajectories (faint symbols) and the three runs
  with different initial velocities (crosses). The grey diagonal line marks $H_R=1$.}
\label{fig:haven}
\end{figure}

The fluctuations in Extended Data Fig.~4c refer to displacements over a single
time interval. The conductivity is obtained from the slope over a range of times
(Supplementary Fig.~\ref{fig:msd}), and its reproducibility can be estimated from the differences among the
three independent trajectories in Extended Data Fig.~4b. On this basis,
determining the conductivity of a given glass to within 20\% requires about ten
trajectories of the same length (Extended Data Fig.~4d). The denominator of the
Haven ratio $H_R=D^*/D_\sigma$ likewise fluctuates strongly, and the temperature
dependence of the Haven ratio obtained from a single simulation is therefore difficult
to interpret (Supplementary Fig.~\ref{fig:haven}).

The large difference in reproducibility between the tracer diffusion coefficient and
the collective conductivity has practical implications for MD simulations of glassy
electrolytes. Increasing the number of Li ions in the simulation cell increases the
number of individual displacements available for averaging. In the Gaussian
approximation of equation~(\ref{eq:chi2}), the relative scatter of the squared net
displacement remains unchanged. Independent trajectories or longer trajectories
sampling more independent time intervals are thus particularly important for the
collective conductivity. Spectral denoising provides another means of improving the
precision of collective transport calculations.\cite{molinari2021} We expect that in
other amorphous electrolytes simulated over comparable times, the scatter among runs
may similarly obscure the temperature dependence of the Haven ratio.

Over a fixed interval, we can average the squared collective displacement over
several hundred isoconfigurational runs.\cite{widmercooper2004,widmercooper2007}
Even a single run contains many strings, so we can also compare the charge
displaced by strings of different lengths and shapes (Supplementary Note~\ref{sec:charge}).

The ratio of the sum of the squared displacements of the individual Li ions to the squared
collective displacement,
$\langle\sum_i|\Delta\mathbf{r}_i|^2\rangle/\langle|\sum_i\Delta\mathbf{r}_i|^2\rangle$,
approaches $H_R$ at long times and is the reciprocal of the ratio in Fig.~3c. Because \tstar{} is
much shorter than the trajectory duration, a single trajectory contains many such intervals, and
the ratio over \tstar{} can be estimated more precisely than $H_R$. In the 10~ns trajectories of
\LPSCl{}, with the averages taken over all time origins spaced by 1~ps, this ratio is
$0.81\pm0.04$, $0.88\pm0.04$, $1.00\pm0.03$, $1.06\pm0.03$, and $1.15\pm0.08$ at 800, 700, 600, 500,
and 400~K, respectively (errors from omitting one of ten 1~ns segments at a time). At 300~K, the trajectory contains fewer than 30 nonoverlapping intervals of
length \tstar{}, and the isoconfigurational runs give $1.21\pm0.12$.
When a common time interval of length 10--200~ps is used at all temperatures, the ratio is
0.85--0.91 at 800~K and 1.04--1.22 at 300~K.

In Supplementary Fig.~\ref{fig:precision-detail}, the self and collective squared displacements are divided by their means at each temperature, which brings temperatures with very different mobilities onto a common scale.
The collective term retains a broad right tail at all temperatures in the three electrolytes, with a standard deviation across time origins of 0.67--0.91 times the mean. For the self term, this ratio is 0.04--0.20. These
distributions describe the scatter from window to window within a trajectory.

In \LPS{} and \LLZO{} at 300 and 400~K, the tracer MSD remains subdiffusive in the fit window, with a log--log slope below 0.7 (Supplementary Fig.~\ref{fig:msd}). These temperatures were not used in the conductivity fits. Even where the tracer slope is well defined, the charge
diffusivity can vary severalfold. In Supplementary Fig.~\ref{fig:haven}b, the three runs with different initial velocities spread out mainly along the $D_\sigma$ axis.

\section{String length and conductivity in single trajectories}\label{sec:tests}

\begin{figure}
\centering
\includegraphics[width=3.33in]{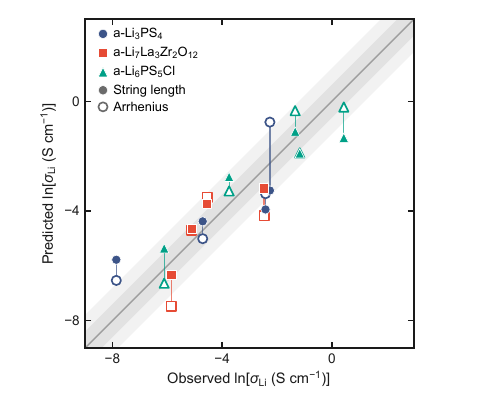}
\caption{\textbf{Predicted versus observed $\ln\sigma_{\mathrm{Li}}$ at temperatures excluded from the fits.} Filled symbols show predictions from the string length, and open symbols show predictions from Arrhenius fits. The two predictions at the same temperature are connected by a line. The diagonal line indicates equality between predicted and observed values. The dark and light bands represent one and two standard deviations of $\ln\sigma_{\mathrm{Li}}$ across trajectories with different initial velocities.}
\label{fig:predicted-conductivity}
\end{figure}

The fluctuations described in Supplementary Note~\ref{sec:dynamics} also limit what can be
inferred from single trajectories about the temperature dependence of the conductivity.
In glass-forming liquids, the strings have
been identified with the cooperatively rearranging regions of the Adam--Gibbs theory,
in which the activation energy increases with the size of these
regions.\cite{starr2013} At temperatures where tracer motion is diffusive, an
activation energy proportional to the string length describes the conductivities of
the three electrolytes, with about 0.07~eV per string member. When the energy per string member is taken from the temperature dependence of \tstar{}, the
conductivities at temperatures excluded from the fits are predicted as accurately as
by Arrhenius fits (Supplementary Fig.~\ref{fig:predicted-conductivity}).

We used one 10~ns trajectory per temperature for one glass of each electrolyte.
Among runs with different initial velocities, the standard deviation of the conductivity is 59--72\% of the mean (Extended Data Fig.~4b).

At the temperatures with diffusive tracer motion, regressing
$\ln\sigma_{\mathrm{Li}}$ on $1000\Lw/T$ with material-specific intercepts and one
common slope gave a slope of $-0.81\pm0.08$ (standard error), which corresponds to 0.070~eV per
string member, with $R^2 = 0.93$, a residual root-mean-square error (RMSE) of 0.66
and a leave-one-out RMSE of 1.00. Arrhenius fits with the same intercepts and one
common activation energy gave $R^2 = 0.90$ and RMSEs of 0.80 and 1.21. At temperatures not used in the fits, the conductivities were predicted from the string length with the energy per string member taken from fits of $\ln\tstar$ against $\Lw/T$ (0.049--0.067~eV) and one constant per electrolyte fitted to the conductivities at the other temperatures. This gave an RMSE of 1.058, a mean absolute error of 0.91
and a median error factor of 2.1, against 1.045, 0.94 and 2.6 for Arrhenius fits of
the conductivities with two parameters per electrolyte. The prediction from the
string length had the lower RMSE in one of the three electrolytes. The difference
between the two predictions lies within the single-trajectory scatter of
$\ln\sigma_{\mathrm{Li}}$, which is 0.55--0.65 when estimated from the relative standard deviations given above. The energies obtained from \tstar{}
are regression coefficients rather than elementary barriers, and the fits of
$\ln\tstar$ against $\Lw/T$ have a lower leave-one-temperature-out error than
Arrhenius fits only in \LPS.

\section{Charge displacement carried by strings}\label{sec:charge}

The influence of backward jumps on tracer diffusion is usually described in terms of
the tracer correlation factor. Ionic conductivity also depends on the
correlations between the displacements of different
ions.\cite{murch1982,marcolongo2017,francelanord2019,vargasbarbosa2020} In fluorite conductors, string lifetimes have been
related to the diffusivity and, through the Nernst--Einstein relation, to the estimated
conductivity.\cite{annamareddy2017} The Nernst--Einstein relation neglects correlations
between the displacements of different ions. In an open chain these correlations increase
the charge displacement, whereas in a closed loop the displacements of its members cancel, as in the cyclic excitations of tetragonal \ce{Li7La3Zr2O12}.\cite{burbano2016}

We classified the strings in the same windows as for the string excess $\Delta$
(1,050, 800, and 600 windows for \LPS{}, \LLZO{}, and \LPSCl{}, respectively). We did not subtract the displacement of
the centre of mass of all atoms, which is at most $3\times10^{-12}$~\AA{} per window. Unless stated otherwise, values in this section are means of the two glass estimates, and sets of three values correspond to \LPS{}, \LLZO{}, and \LPSCl{}, in that order.

\subsection*{Share of the collective displacement}

For every window, $|\mathbf{G}|^2 = \sum_A\mathbf{G}_A\cdot\mathbf{G}$, where $A$
runs over the string members, the mobile \ce{Li+} outside strings, and the other
\ce{Li+}. The share of class $A$ is the ratio of the sums of
$\mathbf{G}_A\cdot\mathbf{G}$ and $|\mathbf{G}|^2$ over all windows of a starting
configuration (equation (3) of the article). The shares of the three classes are 38.3, 12.7, and
49.0\% in \LPS{}, 44.7, 9.3, and 46.1\% in \LLZO{}, and 38.8, 10.7, and 50.5\% in
\LPSCl{}. Their shares of the self displacement are 33.8, 12.6, and 53.6\%, 43.6,
9.6, and 46.7\%, and 45.5, 9.3, and 45.2\% (Supplementary Fig.~\ref{fig:string-shares}b and
Supplementary Table~\ref{tab:string-geometry}). Scaled to the same
number of ions, the mobile ions outside strings would account for 32, 40, and 38\% of the
self displacement, whereas the string members account for 34, 44, and 46\%. Compared with their
share of the self displacement, the share of the string members in the collective
displacement is larger in \LPS{}, comparable in \LLZO{}, and smaller in \LPSCl{},
consistent with the proportions of open chains and closed loops. The
string members comprise 71.9, 80.7, and 80.3\% of the mobile ions, i.e., 3.6, 4.0,
and 4.0\% of all \ce{Li+}.

\subsection*{Topology of the strings}

Among the selected ions, a directed replacement runs from ion $j$ to ion $i$ when $j$
ends the window within $\delta$ of the starting position of $i$. The connected groups
of these replacements are the strings of the main text. A string is a closed loop
when each member has exactly one incoming and one outgoing replacement. For two
members, this is an exchange of sites. A string is an open chain when its $L$ members
are joined by $L-1$ replacements and no member has more than one incoming or one
outgoing replacement. The remaining strings are branched or consist of a loop with an
attached chain. A window contains on average 28, 20, and 39 strings in \LPS{},
\LLZO{}, and \LPSCl{}, of which 89, 81, and 68\% are open chains and 8, 17, and 28\%
closed loops. This difference arises from both composition and temperature.

For string $c$, $\mathbf{G}_c$ is the sum of the displacements of its members and
$S_c$ the sum of their squares. The cross term among all string members of a window,
$|\mathbf{G}_s|^2 - S_s$, is the sum of
$|\mathbf{G}_c|^2 - S_c$ over the strings and of the scalar products
$\mathbf{G}_c\cdot\mathbf{G}_{c'}$ over all pairs of different strings, $c\neq c'$.
In units of $S$, the first part is $0.074 \pm 0.005$, $0.102 \pm 0.008$, and $-0.072
\pm 0.007$ in \LPS{}, \LLZO{}, and \LPSCl{}, respectively, and the second part is
$0.008 \pm 0.022$, $0.035 \pm 0.031$, and $-0.007 \pm 0.027$. In each
electrolyte, most of the cross term among the string members thus arises between members
of the same string. Within the first part,
open chains contribute 0.092, 0.153, and 0.048, and closed loops contribute
$-0.022$, $-0.056$, and $-0.112$. The mean cosine of the angle between the
displacement of a string member and that of the member entering its starting site is
$0.156 \pm 0.006$, $0.117 \pm 0.008$, and $-0.090 \pm 0.006$. Because an exchange of two ions is by
definition a closed loop, an open chain cannot reverse immediately, which by itself
favours a positive mean cosine between consecutive displacements. The values for all
strings are not subject to this selection. Extended Data Fig.~5 shows the same quantities for the 10~ns trajectories at 300--800~K, where the strings were identified at up to 200 time origins per trajectory.
Since the loops become rare on heating, the contribution of the strings to the cross term
between different ions changes with temperature. In \LPSCl{}, it is negative at the lowest
temperature, close to zero at the next, and positive at the higher ones.

The classification depends little on the replacement cutoff. When the first window of
every run is analysed with cutoffs of 0.5 and $0.7\,r_{\mathrm{nn}}$ instead of
$0.6\,r_{\mathrm{nn}}$, the fraction of string members in closed loops changes by at
most two percentage points in each glass, and the ratio
$\sum_c|\mathbf{G}_c|^2/\sum_c S_c$ for all strings by at most 0.03. With the 10\%
most mobile ions in place of the 5\%, closed loops contain 9--13\% of the string
members in \LPS{}, 11--16\% in \LLZO{}, and 19--25\% in \LPSCl{}, and the ratio
remains above unity in \LPS{} and \LLZO{} and below unity in \LPSCl{}.

\subsection*{Anion environment}

\begin{figure}
\centering
\includegraphics[width=\textwidth]{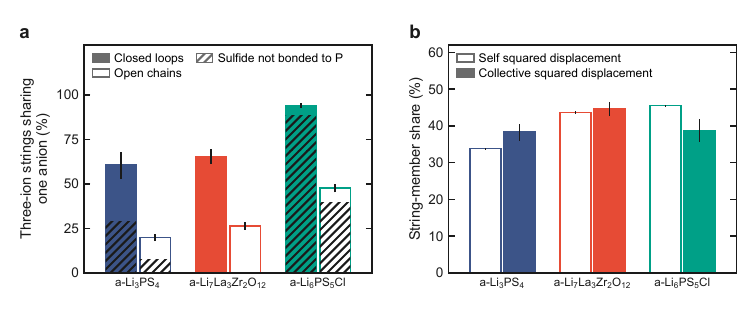}
\caption{\textbf{Anion environment of the strings and their shares of the Li displacement in the isoconfigurational ensembles.} \LPS{} and \LLZO{} at 600~K and \LPSCl{} at 300~K. \textbf{a}, Percentage of three-membered closed loops and open chains whose members are all bonded to one anion in the starting configuration. Hatching indicates a sulfide ion not bonded to phosphorus. \textbf{b}, Shares of the self and collective squared displacements over \tstar{} carried by string members. Error bars are defined in Methods.}
\label{fig:string-shares}
\end{figure}

In each starting configuration, we determined the first minimum of the radial
distribution function between \ce{Li+} and each anion species (S in \LPS{}, O in
\LLZO{}, S and Cl in \LPSCl{}). The minima lie at 3.2--3.5~\AA{} for S,
2.7--2.9~\AA{} for O, and 3.2--3.4~\AA{} for Cl. An anion closer to a \ce{Li+} ion
than this distance was counted as bonded to it. Sulfur atoms without a P atom within
2.6~\AA{} were classified as sulfide ions not bonded to phosphorus. They account for
610 and 624 of the 2,500 S atoms in the two \LPSCl{} glasses and for 84 and 132--133
of the 3,072 S atoms in the two \LPS{} glasses. In \LPSCl{}, such a sulfide ion is
bonded to 6.2 \ce{Li+} on average, a chloride ion to 4.4, and a sulfur atom of a
thiophosphate group to 3.4. In \LPS{}, the corresponding numbers are 5.0 for the
sulfide ions and 3.4 for the sulfur atoms bonded to P, and in \LLZO{} an oxygen atom
is bonded to 2.4 \ce{Li+}. For the strings of the first window of each run, whose
members start from the positions of the starting configuration, we determined whether
one anion is bonded to all members. Among the four-membered strings, this is the case
for 84\% of the closed loops and 26\% of the open chains in \LPSCl{}, 42\% and 3\% in
\LLZO{}, and 30\% and 3\% in \LPS{}. Among three-membered strings (Supplementary Fig.~\ref{fig:string-shares}a), all members are
bonded to the same anion in $60.5 \pm 7.7$\%, $65.5 \pm 4.3$\%, and $94.1 \pm 1.4$\%
of the closed loops and in $19.8 \pm 1.9$\%, $26.3 \pm 2.1$\%, and $47.7 \pm 2.4$\%
of the open chains in \LPS{}, \LLZO{}, and \LPSCl{}, respectively. This anion is a
sulfide ion not bonded to phosphorus in $28.9 \pm 6.4$\% of the closed loops in
\LPS{} and $88.4 \pm 1.9$\% in \LPSCl{}.
Local environments in which several Li ions surround an isolated anion thus favour
exchanges that do not contribute to the conductivity.

\subsection*{Time dependence and consecutive intervals}

For Fig.~3c, the displacements of all \ce{Li+} relative to the
starting configuration were evaluated every 10~ps (20~ps in \LPSCl{}), and
$\langle|\mathbf{G}(t)|^2\rangle/\langle S(t)\rangle$ was obtained from the sums
over the runs of each starting configuration. The curves for the two glasses extend to
200, 160, and 740~ps. For \LPS{}, the runs of one glass extend to 500~ps, where the ratio is $1.05 \pm 0.14$. Measured from the start of each run, this ratio in \LPS{}, \LLZO{}, and \LPSCl{} is
$0.92 \pm 0.08$, $1.34 \pm 0.10$, and $0.83 \pm 0.08$ at \tstar{}, and $0.96 \pm
0.08$, $1.41 \pm 0.11$, and $0.78 \pm 0.06$ at $2\tstar$. These differences between the electrolytes thus persist when the runs are extended beyond \tstar{}. Because every run starts
from one of the starting configurations of its glass, the values at \tstar{} correspond
to the first interval and differ slightly from those obtained over all windows in
Supplementary Table~\ref{tab:string-geometry}, which lists this ratio minus one.

The charge displaced by the strings is also largely retained. The summed displacement of
the string members during the first interval is only weakly anticorrelated with the
displacement of all Li ions during the second. This anticorrelation is much weaker than
that of the Li ions outside the mobile population and is comparable to the correlation
between the successive displacements of an individual string member. There is thus no
indication that the motion of the other ions during the second interval cancels the charge
displaced by the strings during the first. For the consecutive intervals $[0,\tstar]$ and
$[\tstar,2\tstar]$, the ion classes
are those of the first interval. The correlation between the summed displacement of
class $A$ in the first interval, $\mathbf{G}_A^{(1)}$, and that of all \ce{Li+} in
the second interval, $\mathbf{G}^{(2)}$, is measured by
$\langle\mathbf{G}_A^{(1)}\cdot\mathbf{G}^{(2)}\rangle/\langle\mathbf{G}_A^{(1)}\cdot\mathbf{G}^{(1)}\rangle$.
For string members, this ratio is $-0.08 \pm 0.13$, $-0.13 \pm 0.09$, and $-0.20 \pm
0.14$ in \LPS{}, \LLZO{}, and \LPSCl{}, respectively. For \ce{Li+} outside the
mobile ions, it is $-0.48 \pm 0.11$, $-0.37 \pm 0.09$, and $-0.48 \pm 0.12$. When
$\mathbf{G}^{(2)}$ is replaced by the displacement of the same ions in the second
interval, the ratio for string members is $-0.093 \pm 0.005$, $-0.156 \pm 0.007$,
and $-0.139 \pm 0.005$. With unaveraged endpoint positions, the correlation of the
string members with their own subsequent displacements,
$\sum\mathbf{a}_i\cdot\mathbf{b}_i/\sum|\mathbf{a}_i|^2$, is $-0.09$, $-0.16$, and
$-0.14$ in \LPS{}, \LLZO{}, and \LPSCl{}.

\begin{table}
\caption{\textbf{Displacement share, topology and collective displacement of string members in the isoconfigurational ensembles.}}
\label{tab:string-geometry}
\footnotesize
\begin{tabularx}{\textwidth}{@{}>{\raggedright\arraybackslash}Xccc@{}}
\toprule
 & \LPS & \LLZO & \LPSCl \\
\midrule
\multicolumn{4}{@{}l}{\emph{share of the \ce{Li+} displacement over \tstar{} carried by string members (\%)}} \\
\quad self displacement, $S_s/S$ & $33.8 \pm 0.3$ & $43.6 \pm 0.3$ & $45.5 \pm 0.3$ \\
\quad charge displacement, $\mathbf{G}_s\cdot\mathbf{G}/|\mathbf{G}|^2$ & $38.3 \pm 2.3$ & $44.7 \pm 2.0$ & $38.8 \pm 3.0$ \\
\addlinespace
\multicolumn{4}{@{}l}{\emph{string members by topology (\%)}} \\
\quad open chains & $87.9 \pm 0.5$ & $80.9 \pm 0.7$ & $67.5 \pm 0.6$ \\
\quad closed loops & $7.5 \pm 0.4$ & $14.8 \pm 0.6$ & $27.6 \pm 0.6$ \\
\addlinespace
\multicolumn{4}{@{}l}{\emph{squared summed displacement of a string, $\sum_c|\mathbf{G}_c|^2/\sum_c S_c$}} \\
\quad all strings & $1.22 \pm 0.01$ & $1.23 \pm 0.02$ & $0.84 \pm 0.02$ \\
\quad open chains & $1.31 \pm 0.01$ & $1.43 \pm 0.02$ & $1.15 \pm 0.02$ \\
\quad closed loops & $0.059 \pm 0.003$ & $0.052 \pm 0.002$ & $0.056 \pm 0.001$ \\
\addlinespace
string excess $\Delta$ & $+0.042 \pm 0.045$ & $+0.012 \pm 0.077$ & $-0.116 \pm 0.079$ \\
$\langle|\mathbf{G}|^2\rangle/\langle S\rangle - 1$ over all windows & $+0.02 \pm 0.06$ & $+0.34 \pm 0.08$ & $-0.19 \pm 0.06$ \\
\bottomrule
\end{tabularx}

\smallskip
\raggedright\scriptsize
\LPS{} and \LLZO{} at 600~K and \LPSCl{} at 300~K, with intervals of 90, 70, and 360~ps, respectively. The string excess $\Delta$ is defined in equation (4) of the article. Values are means of the two glass estimates, and errors ($\pm$) are defined in Methods.
\end{table}

\section{String excess in the isoconfigurational ensembles}\label{sec:iso}

Each electrolyte was examined on two independently prepared glasses
with five fixed starting configurations per glass (Methods). In \LPS{}
at 600~K, 30 runs per starting configuration gave 300 runs and 1,050 nonoverlapping
windows of 90~ps, close to $\tstar = 92$~ps, with five and two windows per run for the two glasses, respectively. In \LLZO{} at 600~K, 40 runs per starting configuration gave 400 runs and 800 windows of 70~ps, and in \LPSCl{} at 300~K, 30 gave 300 runs and 600 windows of 360~ps, two windows of \tstar{} per run. In each window, the distinct displacement $X = |\mathbf{G}|^2 - S$ splits
additively among string members, the top 5\% mobile \ce{Li+} outside strings, and
all remaining \ce{Li+}. The string excess $\Delta$ (equation (4) of the article) measures the
distinct displacement carried by string members, in units of the total \ce{Li+} self
term $S$, beyond what they would carry at the per-unit-self rate of mobile
non-string \ce{Li+}. For $\Delta$, we subtracted the displacement of the centre of mass of all atoms over the window
from that of each \ce{Li+}. Few mobile \ce{Li+} lie outside strings, 27 to 38 of the 115
per window in \LPS, and on average 14 to 15 of 76 in \LLZO{} and 29 to 31 of 150 in
\LPSCl. The rate of this reference class is therefore the least precise term.

\begin{figure}
\centering
\includegraphics[width=3.33in]{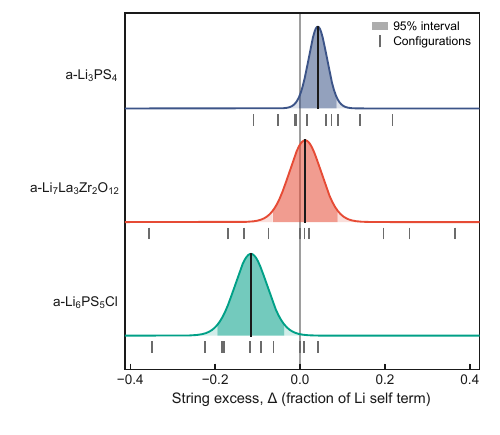}
\caption{\textbf{String excess of the distinct Li displacement.} Curves give $t$ distributions of the
  two-glass string excess $\Delta$ (equation (4) of the article) for \LPS{} and \LLZO{} at 600~K
  and \LPSCl{} at 300~K, centred on the estimate (black line) and scaled by its
  standard error. The dark region marks the 95\% confidence interval and
  grey ticks the ten configuration estimates.}
\label{fig:string-excess}
\end{figure}

Averaged over the two glasses of each composition, $\Delta$ is
$+0.042$ in \LPS{} and $+0.012$ in \LLZO{}, neither of which differs significantly from zero, whereas
\LPSCl{} yields $-0.116$ (Supplementary Fig.~\ref{fig:string-excess} and Supplementary Table~\ref{tab:string-geometry}). Compared with the mobile ions outside strings, the string members thus have a smaller cross term per unit self squared displacement in \LPSCl{}, whereas no difference is resolved in \LPS{} and \LLZO{}. Analysed separately,
the first and second windows of each run give $\Delta = -0.014 \pm 0.105$
and $+0.026 \pm 0.099$ in \LLZO{} and $-0.085 \pm 0.099$
and $-0.146 \pm 0.114$ in \LPSCl. In \LPS{}, $\Delta$ is
$+0.068 \pm 0.033$ with all non-string Li as the reference, $+0.120 \pm 0.111$
with a fixed 2.30~\AA{} string cutoff, and $+0.047 \pm 0.051$
in framework centre-of-mass coordinates. In the glass with five windows per run, the first window of each run gives $+0.172 \pm 0.119$, and the
subsequent windows give $+0.025 \pm 0.069$.

\begin{figure}
\centering
\includegraphics[width=\textwidth]{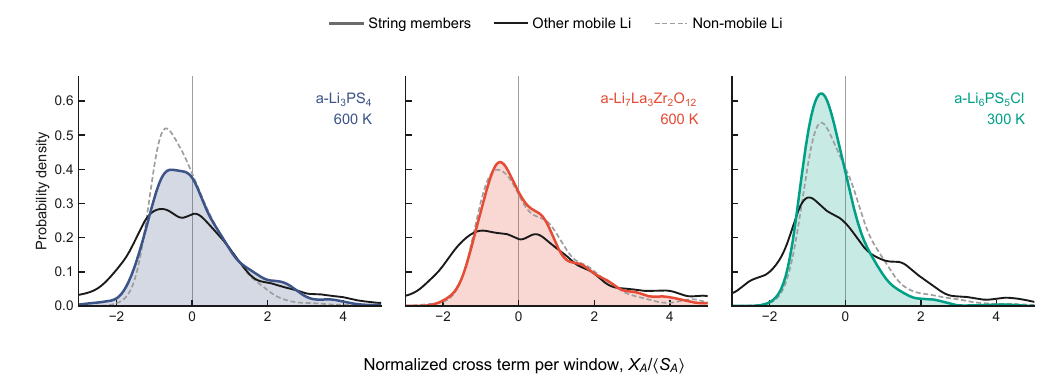}
\caption{\textbf{Distribution of the cross term across windows for each Li class.} The three
  panels are from the isoconfigurational ensembles of \LPS{} at 600~K (90~ps windows),
  \LLZO{} at 600~K (70~ps), and \LPSCl{} at 300~K (360~ps). The horizontal axis shows
  $X_A=\mathbf{G}_A\cdot\mathbf{G}-S_A$ in one window, in units of the mean self
  term $\langle S_A\rangle$ of that class. Coloured curves correspond to string
  members, black curves to mobile Li outside strings, and dashed grey curves to all
  other Li.}
\label{fig:iso-detail}
\end{figure}

Supplementary Fig.~\ref{fig:iso-detail} shows the distribution of the cross term
$X_A=\mathbf{G}_A\cdot\mathbf{G}-S_A$ (Methods) across windows for each class
of Li ions. The plotted quantity is the value of $X_A$ in one
window divided by $\langle S_A\rangle$, the mean of $S_A$ over all windows of the
same starting configuration, so the mean of this quantity over windows is the class
rate $R_A=\sum X_A/\sum S_A$. The two glasses are weighted equally, and the curves
are Gaussian kernel density estimates with a bandwidth of 0.25. The range shown is
$-3$ to 5, with 4--7\% of windows lying outside this range for mobile Li outside
strings and at most 1\% for the other two classes. In a single window,
fluctuations in this quantity reach several units, much larger than the differences
in $R_A$ between classes. For string members, mobile Li outside strings, and all
other Li, respectively, $R_A$ is $+0.160$, $+0.030$, and $-0.068$ in \LPS{}. The corresponding values are $+0.358$, $+0.323$, and $+0.324$ in \LLZO{} and $-0.317$, $-0.066$, and $-0.076$ in \LPSCl{}. In \LPS{}, the cross term of string members is $+0.052 \pm 0.029$ of the total self term $S$. Pairs of string members contribute $+0.082 \pm 0.023$,
and pairs between string members and Li not in any string
contribute $-0.030 \pm 0.020$.

\section{Refilling, closed loops and string displacement}\label{sec:relation}

The ratio of the squared collective displacement of the strings to their self displacement can be
approximated from three quantities. The first is the refilling probability $p$, the probability that the vacated site of an ion in an open
chain is refilled by another member of the same chain. In the calculation of $p$, mobile
ions outside strings were counted as open chains containing a single ion. The second is the
correlation $\kappa$ between successive displacements, the average scalar product of an ion's
displacement and that of the ion refilling its site, divided by the average squared
displacement. The third is the fraction $\phi$ of the self displacement of all strings that
comes from closed loops. We assume that chain lengths follow a geometric distribution, that all chain members have the
same mean squared displacement, that
the correlation between two displacements separated by $k$ replacements in the same chain is
$\kappa^k$, and that closed loops have zero collective displacement. Assigning the ratio of the open
chains to the few branched strings, we obtain
\begin{equation}
  \frac{\sum_c|\mathbf{G}_c|^2}{\sum_c S_c} = (1-\phi)\,\frac{\dfrac{1+p\kappa}{1-p\kappa}-(1-p)^2}{1-(1-p)^2}
  \label{eq:relation}
\end{equation}
The two $(1-p)^2$ terms remove chains of a single ion. The expression $(1+p\kappa)/(1-p\kappa)$ has the
same form as the tracer correlation factor for diffusion by vacancies in
crystals,\cite{compaan1956,murch1989} with $p\kappa$ replacing the mean cosine of the angle
between consecutive jumps. In the simple vacancy mechanism, this cosine is negative for the successive jumps of an atom,
whereas $p\kappa$ is positive for the open chains examined here. The equation has no fitting parameters.

\begin{figure}
\centering
\includegraphics[width=\textwidth]{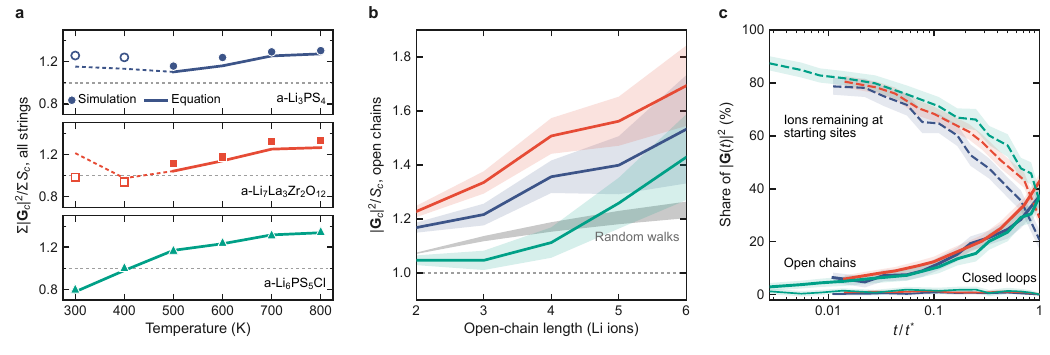}
\caption{\textbf{Refilling, closed loops and string displacement.} \textbf{a}, Ratio of the squared collective displacement of the strings to the sum of the squared displacements of their members in the 10~ns trajectories, from the simulations (symbols) and from equation~(\ref{eq:relation}) (coloured lines). Open symbols and coloured dashed lines indicate temperatures at which tracer motion is not diffusive. \textbf{b}, The same ratio for open chains in the isoconfigurational runs as a function of the number of ions in the chain. The grey band shows the range across the three electrolytes of this ratio for random walks on the same sets of Li sites. Grey dashed lines in \textbf{a} and \textbf{b} mark a ratio of 1. \textbf{c}, Share of the squared collective displacement contributed by ions still at their starting sites at \tstar{} (dashed lines), open chains (thick lines), and closed loops (thin lines) as a function of time in the isoconfigurational runs. The classes are defined by the ion positions at \tstar{}, and the remaining share comes from other ions that have left their starting sites. Coloured shading in \textbf{b} and \textbf{c} is defined in Methods.}
\label{fig:relation}
\end{figure}

For the first interval of the isoconfigurational runs, we obtained $\kappa$ from successive members
of all open chains. Equation~(\ref{eq:relation}) gives ratios of 1.22, 1.22, and 0.89, and the
simulations give 1.20, 1.21, and 0.86 in \LPS{}, \LLZO{}, and
\LPSCl{}, respectively (Supplementary Table~\ref{tab:relation}). When all intervals of each run are
included, as in Supplementary Table~\ref{tab:string-geometry}, equation~(\ref{eq:relation}) gives 1.24, 1.23, and 0.87, and
the simulations give 1.22, 1.23, and 0.84. In \LPSCl{}, closed loops account for a
quarter of the self displacement of the strings, reducing the ratio to below unity.
In equation~(\ref{eq:relation}), 90, 86, and 94\% of the excess above unity in the ratio for open
chains comes from the correlation $\kappa$ between successive members, which is taken from the same
simulations. For members separated by two replacements, the correlations in the simulations are
$0.010 \pm 0.017$, $0.066 \pm 0.015$, and $-0.029 \pm 0.014$, and the values of $\kappa^2$ used in
the equation are 0.049, 0.073, and 0.017. For
the 10~ns trajectories, we obtained $\kappa$ only from open chains of two ions, so the correlations in
longer chains are predicted. At temperatures where tracer motion is diffusive, the predicted
ratio increases with temperature, as does the simulated ratio
(Supplementary Fig.~\ref{fig:relation}a). In \LPSCl{}, the predicted value rises from 0.78 at
300~K to 1.34 at 800~K, and the simulated value rises from 0.81 to 1.35. Both the decrease in
closed loops and the increase in $\kappa$ raise the ratio.

Strings account for 34--46\% of the self displacement of all Li ions. We applied the same
method to all Li ions that have left their starting sites and assumed that the displacements
of ions still at their starting sites are uncorrelated. For all Li ions, this gives ratios of
1.12, 1.12, and 0.93, compared with $0.92 \pm 0.08$, $1.34 \pm 0.10$, and $0.83 \pm 0.08$ in
the simulations. Correlations between different strings, and between strings and ions that
remain at their starting sites, also contribute to this ratio.

The ratio for open chains exceeds unity partly because of replacement itself, since the
refilling ion must move towards the vacated site and the chain cannot immediately reverse direction.
To estimate this contribution, we generated random walks on the Li positions of the starting
configurations. The walks did not visit the same site twice. The step lengths and the offsets
of the refilling ion's final position from the site were drawn from the distributions in the
simulations, and the walk direction had no memory. The random walks give ratios of 1.14,
1.17, and 1.13, compared with 1.29, 1.42, and 1.17 for open
chains in the simulations (Supplementary Fig.~\ref{fig:relation}b). In \LPS{} and \LLZO{}, the
displacements of successive members are therefore more closely aligned than in the random
walks. In \LPSCl{}, the two ratios differ by only 0.04.

The time-dependent Li conductivity is proportional to $\langle|\mathbf{G}(t)|^2\rangle/t$, where
$\mathbf{G}(t)$ is the collective displacement of all Li ions over time $t$. Its decrease from 1~ps to \tstar{} is the counterpart in the time domain of the frequency dispersion of the
conductivity.\cite{funke1993,sidebottom2009} We classified the Li ions by their positions at
\tstar{} and calculated the contribution of each class from the scalar product of its
collective displacement with $\mathbf{G}(t)$. Of this decrease, $82 \pm 3$\%, $83 \pm 2$\%, and
$88 \pm 3$\% come from ions still at their starting sites at \tstar{}. Open chains contribute
$5 \pm 2$\%, $4 \pm 1$\%, and $3 \pm 1$\%, and closed loops contribute $0.3 \pm 0.6$\%,
$0.9 \pm 0.6$\%, and $1.3 \pm 1.1$\%. The remaining 13, 12, and 8\% come from the other ions
that have left their starting sites. The share of open chains in the squared collective displacement
therefore increases with time, reaching $37 \pm 4$\%, $43 \pm 3$\%, and $37 \pm 4$\% at
\tstar{} (Supplementary Fig.~\ref{fig:relation}c).

\begin{table}
\caption{\textbf{Refilling, closed loops and the squared summed displacement of the strings.}}
\label{tab:relation}
\footnotesize
\begin{tabular*}{\textwidth}{@{\extracolsep{\fill}}lccc@{}}
\toprule
 & \LPS & \LLZO & \LPSCl \\
\midrule
refill probability $p$ & $0.462 \pm 0.006$ & $0.522 \pm 0.006$ & $0.487 \pm 0.005$ \\
correlation of neighbouring displacements $\kappa$ & $0.221 \pm 0.010$ & $0.270 \pm 0.009$ & $0.132 \pm 0.010$ \\
share of closed loops $\phi$ & $0.073 \pm 0.007$ & $0.144 \pm 0.009$ & $0.249 \pm 0.009$ \\
\addlinespace
\multicolumn{4}{@{}l}{\emph{all strings, $\sum_c|\mathbf{G}_c|^2/\sum_c S_c$}} \\
\quad equation~(\ref{eq:relation}) & $1.22 \pm 0.02$ & $1.22 \pm 0.02$ & $0.89 \pm 0.02$ \\
\quad simulation & $1.20 \pm 0.03$ & $1.21 \pm 0.03$ & $0.86 \pm 0.02$ \\
\addlinespace
\multicolumn{4}{@{}l}{\emph{open chains}} \\
\quad equation~(\ref{eq:relation}), $\phi=0$ & $1.32 \pm 0.02$ & $1.43 \pm 0.02$ & $1.19 \pm 0.02$ \\
\quad simulation & $1.29 \pm 0.03$ & $1.42 \pm 0.03$ & $1.17 \pm 0.03$ \\
\quad random walks & $1.14$ & $1.17$ & $1.13$ \\
\bottomrule
\end{tabular*}

\smallskip
\raggedright\scriptsize
First interval of the isoconfigurational runs, \LPS{} and \LLZO{} at 600~K and \LPSCl{} at 300~K. The quantity $\phi$ is the share of the self displacement of the strings carried by closed loops. Values are means of the two glass estimates, and errors ($\pm$) are defined in Methods.
\end{table}

\section{Refilling and strings in lithium silicate glasses}\label{sec:silicates}

We performed the same analysis on molecular dynamics trajectories of two lithium silicate
glasses. For \ce{Li2SiO3}, we used the potential of Habasaki and Okada,\cite{habasaki1992} with
parameters in the Buckingham plus Coulomb form given by Banhatti and
Heuer,\cite{banhatti2001} at a density of 2.34~g\,cm$^{-3}$. The glass was melted at 3000~K for
100~ps, cooled to 1500~K at 10~K\,ps$^{-1}$, held at 1500~K for 12~ns and cooled to the target
temperature at 0.1~K\,ps$^{-1}$. After equilibration in the NVT ensemble (0.5~ns, or 0.2~ns at
1500~K), we collected 2--26~ns trajectories in the NVE ensemble. We used eight glasses of 1,152
atoms and two of 4,800 atoms, and one of the 4,800-atom melts was also cooled ten times
faster. The \ce{Li2Si2O5} glass contained 4,860 atoms at a density of 2.35~g\,cm$^{-3}$ and was
modelled with the potential of Pedone et al.\cite{pedone2006} We cooled the melt from 4000~K to
300~K at 1~K\,ps$^{-1}$, heated it at the same rate to the target temperature, equilibrated it
for 0.2~ns and collected 4~ns trajectories in the NVT ensemble. The time step was 1~fs, and
long-range Coulomb interactions were calculated with the particle--particle particle--mesh
method. The cutoff distance for short-range interactions was 10~\AA{} in \ce{Li2SiO3} and
5.5~\AA{} in \ce{Li2Si2O5}. For \ce{Li2SiO3}, we added a short-range repulsive term to avoid the
unphysical attraction of the Buckingham form at very short distances. No pair of atoms entered
this range during the simulations. The Li positions were saved every 1~ps. The definitions of
\tstar{}, strings, refills, and returns were the same as in the article. The return
probability was calculated only for glasses with $\tstar \geq 5$~ps.

\begin{figure}
\centering
\includegraphics[width=\textwidth]{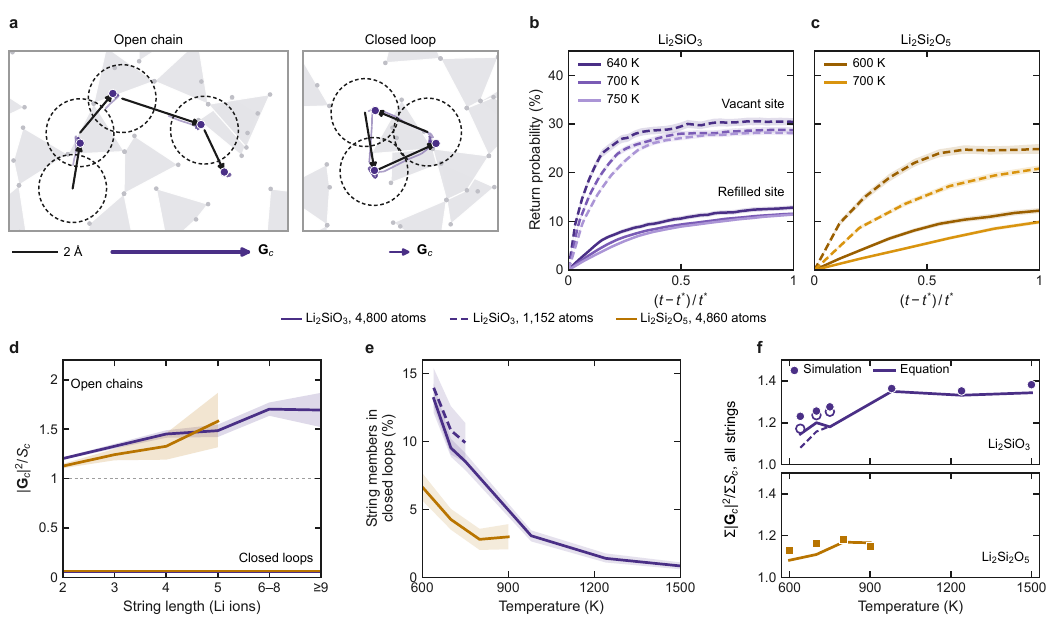}
\caption{\textbf{Return, open chains and closed loops in lithium silicate glasses.} \textbf{a}, An open chain and a closed loop in \ce{Li2SiO3} at 640~K. Dashed circles (radius $\delta$) mark the starting sites, thin lines show the trajectories over \tstar{}, and black arrows show the displacement of each member. The arrow below each frame shows the summed displacement $\mathbf G_c$ on the same scale. Grey polygons represent \ce{SiO4} tetrahedra, and grey dots represent O atoms. \textbf{b}, \textbf{c}, For Li ions in \ce{Li2SiO3} (\textbf{b}, 4,800 atoms) and \ce{Li2Si2O5} (\textbf{c}) that have left their starting site by \tstar{}, the percentage within $\delta$ of that site as a function of time after \tstar{}, with the site vacant (dashed lines) or refilled (solid lines) at \tstar{}. \textbf{d}, Ratio of the squared summed displacement to the sum of the squared displacements of the members for open chains, against the number of ions in the chain. Data are pooled over 640--750~K for \ce{Li2SiO3} (4,800 atoms) and over 600 and 700~K for \ce{Li2Si2O5}. The horizontal lines near zero show this ratio for closed loops. \textbf{e}, Percentage of string members in closed loops. \textbf{f}, The ratio in \textbf{d} for all strings as a function of temperature, from the simulations (symbols) and from equation~(\ref{eq:relation}) (lines). Open symbols and the dashed line represent \ce{Li2SiO3} with 1,152 atoms. Shading is defined in Methods and, for \textbf{e}, in Supplementary Table~\ref{tab:silicates}.}
\label{fig:silicates}
\end{figure}

In every data set, the probability that a departing ion returns drops by about half or more when
its vacated site is refilled by another Li ion (Supplementary Fig.~\ref{fig:silicates}b,c and
Supplementary Table~\ref{tab:silicates}). In \ce{Li2SiO3} at 640~K, the return probability falls
from 30.4\% to 12.8\%, and boxes of side length 23 and 37~\AA{} give the same values. In
\ce{Li2Si2O5} at 600~K, it falls from 24.9\% to 12.2\%. In \ce{Li2SiO3} at 640--750~K, comparing
the motion of the same ion at different times shows that the return probability is 17--19
percentage points lower when the vacated site is refilled. In open chains, the displacements of
the members add up, and the ratio of the squared collective displacement to the sum of the
squared displacements of the members is 1.36--1.41 in \ce{Li2SiO3} and 1.18--1.21 in
\ce{Li2Si2O5}. In closed loops, the displacements of the members cancel, and this ratio does not
exceed 0.07 (Supplementary Fig.~\ref{fig:silicates}a,d and Supplementary Table~\ref{tab:silicates}). As in the three electrolytes, closed loops
become more common on cooling. In \ce{Li2SiO3}, the fraction of string members in closed loops
increases from less than 1\% at 1500~K to 13--14\% at 640~K
(Supplementary Fig.~\ref{fig:silicates}e). The two potentials, two box sizes, and two cooling
rates give the same behaviour.

We applied equation~(\ref{eq:relation}) to these glasses, with $\kappa$ obtained from open chains of
two ions (Supplementary Fig.~\ref{fig:silicates}f). In \ce{Li2SiO3} with 4,800 atoms, the calculated
ratio for all strings increases from 1.15 at 640~K to 1.34 at 1500~K, and the simulated ratio
increases from 1.23 to 1.38. In \ce{Li2Si2O5}, the calculated ratio is 1.08--1.17, and the simulated
ratio is 1.13--1.18. Across all data for both glasses, the calculated ratio is 0.05 lower on
average, with a maximum difference of 0.11.

\begin{table}
\caption{\textbf{Return probability and string topology in lithium silicate glasses.}}
\label{tab:silicates}
\footnotesize
\begin{tabular*}{\textwidth}{@{\extracolsep{\fill}}lrrccccc@{}}
\toprule
 & & & \multicolumn{2}{c}{return (\%)} & \multicolumn{2}{c}{$\sum_c|\mathbf{G}_c|^2/\sum_c S_c$} & members in \\
\cmidrule{4-5}\cmidrule{6-7}
$T$ (K) & glasses & \tstar{} (ps) & vacant & refilled & open chains & closed loops & loops (\%) \\
\midrule
\multicolumn{8}{@{}l}{\ce{Li2SiO3}, 1,152 atoms, 23.1~\AA} \\
\quad 640 & 8 & 28--55 & $30.4 \pm 1.0$ & $12.8 \pm 0.8$ & $1.36 \pm 0.08$ & $0.052 \pm 0.006$ & $14.0 \pm 1.4$ \\
\quad 700 & 8 & 18--32 & $28.7 \pm 0.6$ & $11.9 \pm 0.7$ & $1.38 \pm 0.07$ & $0.053 \pm 0.003$ & $10.8 \pm 1.8$ \\
\quad 750 & 8 & 12--19 & $27.4 \pm 0.8$ & $11.1 \pm 0.4$ & $1.38 \pm 0.06$ & $0.053 \pm 0.004$ & $9.9 \pm 1.4$ \\
\quad 750\textsuperscript{\emph{a}} & 8 & 15--19 & $28.1 \pm 1.1$ & $11.3 \pm 0.7$ & $1.36 \pm 0.04$ & $0.055 \pm 0.006$ & $10.0 \pm 2.2$ \\
\addlinespace
\multicolumn{8}{@{}l}{\ce{Li2SiO3}, 4,800 atoms, 37.1~\AA} \\
\quad 640 & 1 & 34 & $30.4 \pm 0.8$ & $12.8 \pm 0.5$ & $1.41 \pm 0.04$ & $0.049 \pm 0.004$ & $13.2 \pm 1.1$ \\
\quad 700 & 2 & 20--23 & $28.7 \pm 0.6$ & $11.6 \pm 0.3$ & $1.38 \pm 0.03$ & $0.053 \pm 0.004$ & $9.5 \pm 0.7$ \\
\quad 750 & 2 & 14--16 & $28.1 \pm 0.4$ & $11.4 \pm 0.3$ & $1.39 \pm 0.03$ & $0.054 \pm 0.004$ & $8.5 \pm 0.6$ \\
\quad 980 & 2 & 4--5 & $20.1 \pm 0.6$\textsuperscript{\emph{b}} & $7.9 \pm 0.3$\textsuperscript{\emph{b}} & $1.40 \pm 0.02$ & $0.064 \pm 0.008$ & $3.1 \pm 0.4$ \\
\quad 1240 & 2 & 2 & -- & -- & $1.36 \pm 0.02$ & $0.063 \pm 0.013$ & $1.4 \pm 0.3$ \\
\quad 1500 & 2 & 1 & -- & -- & $1.38 \pm 0.02$ & $0.066 \pm 0.015$ & $0.9 \pm 0.3$ \\
\addlinespace
\multicolumn{8}{@{}l}{\ce{Li2SiO3}, 4,800 atoms, cooled ten times faster} \\
\quad 700 & 1 & 27 & $29.8 \pm 1.6$ & $11.4 \pm 0.9$ & $1.38 \pm 0.04$ & $0.052 \pm 0.005$ & $8.3 \pm 0.9$ \\
\quad 980 & 1 & 4 & -- & -- & $1.40 \pm 0.03$ & $0.065 \pm 0.012$ & $3.3 \pm 0.6$ \\
\addlinespace
\multicolumn{8}{@{}l}{\ce{Li2Si2O5}, 4,860 atoms, 38.5~\AA} \\
\quad 600 & 1 & 9 & $24.9 \pm 1.0$ & $12.2 \pm 0.6$ & $1.19 \pm 0.04$ & $0.065 \pm 0.010$ & $6.7 \pm 1.0$ \\
\quad 700 & 1 & 5 & $20.8 \pm 0.7$ & $9.9 \pm 0.4$ & $1.20 \pm 0.03$ & $0.059 \pm 0.011$ & $4.3 \pm 0.8$ \\
\quad 800 & 1 & 3 & -- & -- & $1.21 \pm 0.03$ & $0.069 \pm 0.020$ & $2.8 \pm 0.8$ \\
\quad 900 & 1 & 2 & -- & -- & $1.18 \pm 0.03$ & $0.060 \pm 0.016$ & $3.0 \pm 0.9$ \\
\bottomrule
\end{tabular*}

\smallskip
\raggedright\scriptsize
Return, probability that a departed Li ion lies within $\delta$ of its starting site at $2\tstar$ when the site is vacant or refilled at \tstar{}, evaluated for glasses with $\tstar\geq5$~ps. The range of \tstar{} is over the glasses. Errors ($\pm$) are evaluated over the eight glasses or, for one or two glasses, over time origins (Methods). \textsuperscript{\emph{a}}Second set of initial velocities. \textsuperscript{\emph{b}}One glass.
\end{table}

\bibliographystyle{naturemag}
\bibliography{references}